\newcommand{\FirstAuthor}{Guanhao Lu}
\newcommand{\SecondAuthor}{Kun An}
\newcommand{\PaperAuthor}{\FirstAuthor, \SecondAuthor}
\newcommand{\PaperAffiliation}{The Key Laboratory of Road and Traffic Engineering
  of the Ministry of Education, Tongji University}
\documentclass[11pt,a4paper]{article}
\usepackage[a4paper,left=27mm,right=27mm,top=26mm,bottom=26mm,
            headheight=15pt,headsep=7mm,footskip=13mm]{geometry}
\usepackage{amsmath,amssymb,amsthm,mathtools,booktabs,array,enumitem}
\usepackage{graphicx,xcolor,fancyhdr,needspace,etoolbox}
\usepackage[font=small,labelfont=bf,labelsep=quad]{caption}
\usepackage{fontspec}
\usepackage{tikz}
\usepackage{microtype}
\definecolor{link}{HTML}{153F65}
\usepackage[unicode,colorlinks=true,allcolors=link,bookmarksnumbered,
            pdfdisplaydoctitle=true,hypertexnames=false]{hyperref}
\usepackage{bookmark}
\newcommand{\OPT}{\operatorname{OPT}}
\newcommand{\BCR}{\mathrm{Forest\text{-}BCR}}
\newcommand{\dist}{\operatorname{dist}}
\newcommand{\authoremail}[1]{\href{mailto:#1}{\texttt{#1}}}
\newcommand{\paperbyline}{%
  \par\bigskip
  \begingroup
  \renewcommand{\thefootnote}{\fnsymbol{footnote}}%
  \large
  \FirstAuthor\footnote{\hangindent=1.8em\PaperAffiliation.\newline
    \authoremail{luguanhao@tongji.edu.cn}. Corresponding author.}%
  \hspace{3em}%
  \SecondAuthor\footnote{\hangindent=1.8em\PaperAffiliation.\newline
    \authoremail{kunan@tongji.edu.cn}.}\par
  \setcounter{footnote}{0}%
  \endgroup}
\setlist{topsep=.35em,itemsep=.2em,parsep=0pt,leftmargin=1.85em}
\allowdisplaybreaks[2]
\AddToHook{cmd/section/before}{\Needspace{8\baselineskip}}
\AddToHook{cmd/subsection/before}{\Needspace{5\baselineskip}}
\AtBeginEnvironment{lemma}{\Needspace{4\baselineskip}}
\AtBeginEnvironment{theorem}{\Needspace{5\baselineskip}}
\AtBeginEnvironment{proposition}{\Needspace{4\baselineskip}}
\hypersetup{pdftitle={The integrality gap of the bidirected cut relaxation for Steiner forest is less than two},
 pdfauthor={\PaperAuthor},pdfkeywords={Steiner forest, Forest-BCR, integrality gap, primal-dual method}}
\theoremstyle{plain}
\newtheorem{theorem}{Theorem}[section]
\newtheorem{lemma}[theorem]{Lemma}
\newtheorem{proposition}[theorem]{Proposition}
\newtheorem{corollary}[theorem]{Corollary}
\theoremstyle{remark}

\theoremstyle{definition}

\begin{document}
\thispagestyle{plain}

\begin{center}
{\LARGE\bfseries The integrality gap of the bidirected cut\\[.12em]
relaxation for Steiner forest is less than two\par}
\paperbyline
\end{center}
\begin{abstract}
We study the root-assignment bidirected cut relaxation for Steiner forest.
For every finite feasible instance with nonnegative edge costs and every
representation by demand pairs, we prove that the minimum cost of a
feasible forest is at most \(2-10^{-80}\) times the value of the
relaxation. The proof relates the growth of active components to the
largest assignment of an unsatisfied demand to each root. If the
integer optimum is close to twice the fractional cost, the integral
of these maxima, multiplied by two, must account for almost all the
fractional cost. We prove this by replacing paths that reuse capacity
and matching copies at common points of the original graph. We then
use a packing of rooted arborescences to obtain an independent rounding
bound that improves as this integral increases. No half-integrality
assumption is required.
\end{abstract}
{\small\noindent\textbf{Keywords.} Steiner forest, bidirected cut relaxation, integrality gap,
primal-dual method, arborescence packing.\par
\noindent\textbf{Mathematics Subject Classification (2020).} Primary 90C27. Secondary 05C85, 68W25.\par}

\section{Introduction}\label{sec:intro}

In the Steiner forest problem one buys edges of a finite undirected graph
so that the endpoints of each prescribed demand pair are connected.
With nonnegative costs, a minimum-cost solution can always be taken
to be a forest. Write \(\OPT\) for its cost. For the bidirected cut
relaxation of Byrka, Grandoni and Traub~\cite{BGT}, write \(B\) for the
optimum value. This relaxation, denoted by \(\BCR\), divides the unit
requirement of each pair among possible roots. For any one root, the
same directed capacities certify connectivity for many different
endpoints. The extent to which this sharing can reduce the fractional
cost is the issue addressed here.

\begin{theorem}\label{thm:main}
For every feasible Steiner forest instance on a finite undirected graph
with nonnegative edge costs, and every representation of the
requirements by demand pairs,
\[
                         \OPT\le (2-10^{-80})B .
\]
\end{theorem}

The bound is uniform in the representation, even though two equivalent
lists of demand pairs can have different LP values~\cite{BGT}.
Taking the supremum of \(\OPT/B\) over instances with \(B>0\)
gives an integrality gap strictly less than two. The improvement is
small. The argument establishes existence and does not give a
polynomial-time implementation of all its steps.

\subsection{Related work}
The primal-dual algorithms of Agrawal, Klein and Ravi~\cite{AKR} and
Goemans and Williamson~\cite{GW} give the classical factor of two.
The undirected cut relaxation already has gap two in the limit on
unit-cost cycles with all vertices required to be connected. Indeed,
assigning half a unit to each edge is feasible, whereas a spanning
tree omits only one edge. Ahmadi et al.~\cite{AGHJM} obtained a
\(2-10^{-11}\) approximation for Steiner forest. Gupta and
Traub~\cite{GT} subsequently obtained a factor of \(1.994\).
These guarantees compare an algorithm's cost with \(\OPT\). The
comparison with \(B\) in Theorem~\ref{thm:main} requires a separate
argument.

For Steiner tree, Byrka, Grandoni and Traub~\cite{BGTtree} proved an
upper bound of \(1.9988\) on the integrality gap of the bidirected cut
relaxation. Paschmanns and Traub~\cite{PT} improved it to \(1.898\).
For forests, Byrka, Grandoni and Traub~\cite{BGT} proved a lower bound
of \(3/2\) and asked, immediately after their Theorem~4, whether the
upper bound of two can be improved. Their rounding guarantee of \(16/9\)
applies to a supplied half-integral solution. Alimi~\cite{Alimi}
obtained \(8/5\) under the same hypothesis. Theorem~\ref{thm:main}
allows arbitrary fractional solutions.

\subsection{Proof strategy}
Normalize a feasible fractional solution to have cost one. Grow all
components that separate a demand, and let \(\tau_p\) be the time
at which the endpoints of \(p\) first belong to one component.
If \(z_p^r\) denotes the fraction of \(p\) assigned to root \(r\), set
\[
 A=2\int_0^\infty\sum_r\max_{p:\,\tau_p>t}z_p^r\,dt,
 \qquad \max\varnothing=0 .
\]
Taking a maximum avoids counting the same assignment level at a root
more than once. The cut constraints give \(A\le1\). The argument
hinges on a converse of a different kind. If \(\OPT\) is very close
to two, then \(A\) must be close to one.

Section~\ref{sec:prelim} states this stability estimate and a second
bound for rounding when \(A\) is large, and derives the main theorem.
For stability we decompose the growth tree into paths and select
representatives whose early connection would save a large amount of
future growth (Section~\ref{sec:paths}). Two obstacles prevent a
direct estimate. Different representatives can reuse the same
capacity, and paths meeting in the growth tree can be far apart in the
graph. Section~\ref{sec:replacement} controls repeated use by a weighted
shortest-path argument. Sections~\ref{sec:early} and~\ref{sec:glue}
match copies of paths at points of the graph and compare the cost of
the resulting connections with the growth they save.

The rounding bound uses the same assignment levels in a different
way. Section~\ref{sec:groups} transfers them to representative
demands and bounds the overlap of two flows to a common sink.
In Section~\ref{sec:round}, a packing of arborescences supplies
alternative connections for these demands. By choosing connections
jointly, we reduce the cost of satisfying the remaining demands.

\section{The relaxation, growth and two quantitative bounds}\label{sec:prelim}
\subsection{The linear program}

Let \(G=(V,\mathcal E)\) have edge costs \(c_e\ge0\) and an indexed
family \(\mathcal P\) of unordered demand pairs. Replace each edge by
two opposite arcs, each with the cost of the edge, to obtain the arc
set \(\mathcal D\). For \(U\subseteq V\), let \(\delta^+(U)\) denote
the arcs leaving \(U\), and let \(\delta U\) contain all arcs crossing
the cut, in either direction. For an arc vector \(x\) write
\(x(F)=\sum_{a\in F}x_a\). The relaxation is
\begin{equation}\label{eq:lp}
\begin{aligned}
 B=\min\quad &L=\sum_{r\in V}\sum_{a\in\mathcal D}c_ax_a^r\\
 \text{subject to}\quad
 &\sum_{r\in V}z_p^r=1 && (p\in\mathcal P),\\
 &x^r(\delta^+(U))\ge z_p^r
 && (p\in\mathcal P,\ U\subseteq V,\ r\notin U,\ p\cap U\ne\varnothing),\\
 &x_a^r,\ z_p^r\ge0 && (r\in V,\ a\in\mathcal D,\ p\in\mathcal P).
\end{aligned}
\end{equation}
The cut condition includes sets containing both endpoints. We may
reduce assignment sums greater than one to equality. Orienting each
tree of a feasible forest towards one of its vertices and assigning
every pair in the tree to that root proves \(B\le\OPT\).
For fixed \(r,p\), either endpoint can send \(z_p^r\) units to \(r\)
under \(x^r\) by max-flow min-cut. We call this a \emph{witness flow}
and allow an empty path when the endpoint is \(r\). Different witness
flows may use the~same~capacity.

For the rest of the argument we use the following normalization.
The graph is connected, the demand family is nonempty and contains
no trivial pairs, all costs are positive and rational, and we fix a
rational feasible solution.
Scale costs to give \(L=1\). Choose a common unit \(\mu=1/N\),
\(N\) a positive integer, so that every capacity and assignment is an
integer multiple of \(\mu\). By integrality of maximum flow after
scaling, we may decompose the witness flows into simple path copies of
mass \(\mu\), deleting cycles. We justify the normalization in the
proof of Theorem~\ref{thm:main} below.

Set \(X_U^r=x^r(\delta U)\) and \(X_U=\sum_rX_U^r\). If \(U\)
separates the endpoints of \(p\), apply \eqref{eq:lp} on the side
excluding \(r\) to obtain
\begin{equation}\label{eq:cut}
 X_U^r\ge z_p^r,\qquad X_U\ge1,\qquad
 \sum_r(X_U^r-z_p^r)=X_U-1 .
\end{equation}
For each \(r\) the capacity directed away from the side containing
\(r\) is at most \(X_U^r-z_p^r\).

\subsection{Growth and the induced tree metric}
Start with singleton components. A component is \emph{active} if it
separates a demand. Every active component pays at rate one towards
each edge leaving it. As soon as an edge has been paid for in full,
it is tight. Merge all components joined by tight edges and repeat
until no active component remains. Read the state after all mergers
at the same time. The process has finitely many events. We ignore
event times in integrals and extend the final inactive state indefinitely.
Let \(\mathcal A_t\) denote the active components and \(U_t(v)\) the
component containing \(v\). Put
\[
 D=\int_0^\infty|\mathcal A_t|\,dt,\quad E=1-D,\qquad
 H_v(t)=\int_0^t\mathbf1_{\{U_s(v)\in\mathcal A_s\}}\,ds .
\]
Time integrals without limits are over \([0,\infty)\).
Let \(d_v\) be the start of the first interval of positive duration
on which \(U_t(v)\) is inactive. We call \(v\) \emph{alive} at
\(t<d_v\). Until time \(\tau_p\), when the endpoints of \(p\) first
merge, both endpoints are alive. Every active component thus contains
a live vertex, although it may also contain vertices that ceased to
be alive earlier.

Form a rooted tree \(T\) of the merger history. Each component is
joined to its parent by an edge of length equal to its active lifetime.
Attach the final components to a common virtual root by edges of
length zero and contract all zero-length edges. Each positive-length
edge retains its growth time interval. Upwards means towards the
virtual root. Write \(\phi(v)\) for the image of vertex \(v\).
For every original edge \(uv\), the total payment equals
\(d_T(\phi(u),\phi(v))\le c_{uv}\), since payments accrue on the two
branches exactly until the endpoints merge.

\begin{figure}[htbp]
\centering
\begin{tikzpicture}[x=1cm,y=1cm,font=\small,line cap=round,
 dot/.style={circle,fill=black,inner sep=1.5pt},
 port/.style={circle,draw=link,line width=1.05pt,fill=white,inner sep=2pt}]
 \draw[link!80,dashed,rounded corners=9pt] (-.65,-.50) rectangle (1.80,2.10);
 \node[link] at (.63,.80) {\(U\)};
 \draw[line width=.7pt] (0,1.6) node[dot,label=left:\(u\)] {}
 -- node[above,pos=.74] {\(4\)} (4.8,1.6) node[dot,label=right:\(a\)] {}
 -- node[left] {\(2\)} (4.8,0) node[dot,label=right:\(b\)] {}
 -- node[below,pos=.26] {\(4\)} (0,0) node[dot,label=left:\(v\)] {}
 -- node[left] {\(2\)} cycle;
 \node[port,label=above right:\(p\)] at (1.80,1.6) {};
 \node[port,label=below right:\(q\)] at (1.80,0) {};
 \draw[->,semithick] (5.6,.8) -- node[above] {\(\phi\)} (6.7,.8);
 \begin{scope}[shift={(7.4,-.14)}]
 \draw[line width=.7pt] (0,0) node[dot,label=below:\(\phi(u)\)] {}
 -- (.76,.94) node[dot] {} -- (1.52,0) node[dot,label=below:\(\phi(v)\)] {};
 \draw[line width=.7pt] (2.94,0) node[dot,label=below:\(\phi(a)\)] {}
 -- (3.70,.94) node[dot] {} -- (4.46,0) node[dot,label=below:\(\phi(b)\)] {};
 \draw[line width=.7pt] (.76,.94) -- (2.23,2.12) node[dot] {} -- (3.70,.94);
 \node[port] at (1.495,1.53) {};
 \node[anchor=east,text=link] at (1.42,1.80) {\(\phi(p)=\phi(q)\)};
 \end{scope}
\end{tikzpicture}
\caption{Costs in this example are unscaled. Demands are \(\{u,a\}\) and \(\{v,b\}\). Edge labels are costs. Component \(U=\{u,v\}\) forms at time \(1\), and both demands are satisfied at time \(2\). At time \(3/2\) the two ports \(p,q\) of the cut of \(U\) have the same tree image.
}\label{fig:ports}
\end{figure}
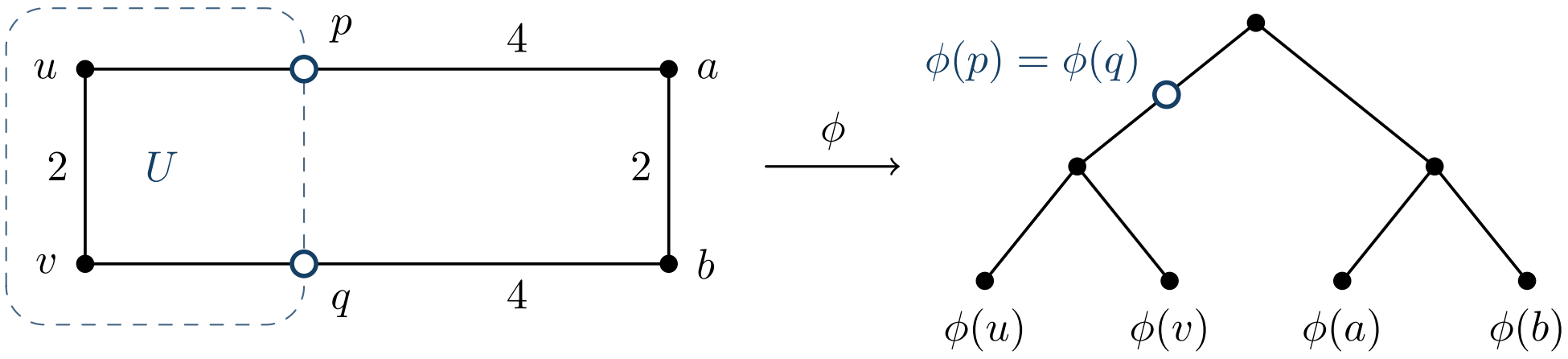

View the graph as a network of line segments with shortest-path
distance \(d_G=\dist_G\). Map each edge at constant speed onto the
tree path between its endpoint images. This extends \(\phi\) to a
nonexpansive map. A point inside a positive-length tree edge represents
an active cut. On each graph edge crossing this cut there is a unique
point mapped to that tree point, called a \emph{port}. Distinct ports
with the same image need not be connected at zero cost (Figure~\ref{fig:ports}).

For any graph point \(x\) put \(d_r(x)=d_T(\phi(x),\phi(r))\).
For a directed segment from \(a\) to \(b\) define the error
\[
 q_r(ab)=c(ab)+d_r(b)-d_r(a),\qquad
 Q=\sum_{r\in V}\sum_{a\in\mathcal D}x_a^r q_r(a).
\]
Here \(c\) denotes physical length, extended additively to paths.
The error is additive and \(0\le dq_r\le2\,dc\). Let \(d_T(a)\)
denote the tree distance between the endpoints of an arc \(a\).
Summing payments cut by cut gives
\begin{equation}\label{eq:slack}
\begin{aligned}
 E&=\sum_{r,a}x_a^r(c_a-d_T(a))+
 \int\sum_{U\in\mathcal A_t}(X_U-1)\,dt\ge0,\\
 Q&\le2E .
\end{aligned}
\end{equation}
Indeed, the error of an arc is its length minus its tree length plus
twice the part of the tree length traversed away from \(\phi(r)\).
The last part, summed with capacity weights, is at most the integral
in the first line by \eqref{eq:cut}.

\subsection{Savings from identifying vertices}
Suppose we have bought connections within prescribed sets of
vertices. Record the equivalence relation generated by these sets,
ignoring any additional connections the purchases provide. At time
\(t\), add the identifications induced by \emph{all} original growth
components, active or inactive. If \(k_t\) resulting classes contain
an active component, define the gain and its marginal by
\[
 \mathcal G=2\int(|\mathcal A_t|-k_t)\,dt,\qquad
 \Delta\mathcal G(W)=\mathcal G_{\mathrm{new}}-\mathcal G ,
\]
where the new gain also identifies the vertices of \(W\).
Write \(b_+=\max\{b,0\}\).

\begin{lemma}[Timed contraction]\label{lem:contraction}
In addition to the purchases, a cost of at most \(2D-\mathcal G\)
suffices to satisfy all demands.
\end{lemma}
\begin{proof}
Use the timed growth idea of Gupta and Traub~\cite{GT}. On the quotient
by the recorded purchases, restart growth, declaring a new component
active at time \(t\) if it contains any original vertex with \(d_v>t\).
Continue until all these deadlines have passed.

Every original component stays inside a new component. Indeed, as long
as containment holds, a new component containing an original active
component must be active. An edge still crossing new components has
crossed them from time zero, and has also crossed original components
throughout. The payment from each endpoint in the new process is at
least that in the original one. Its endpoints therefore merge no later
than the time at which it becomes tight in the original process.
Induction over events proves containment and thus feasibility.
Every new component is a union of the classes counted or ignored in
the definition of \(k_t\), and each new active component contains an
original active component. Hence at most \(k_t\)~are~active.

At each merger choose newly tight edges to form a spanning forest of
the merging components. Prune the final forest to an inclusion-minimal
feasible subforest. At any given time, shrinking the then current new
components leaves the surviving crossing edges acyclic, because each
such component was connected in the forest before pruning. An inactive
new component cannot separate a demand. Otherwise the demand is still
unsatisfied in the original process and its endpoint in the component
is alive. Nor can such a component be a leaf in the contracted forest,
since then its only crossing edge could be deleted. Thus the sum of
the degrees of active components is at most twice their number.
Integrating counts the full cost of the surviving tight edges and gives
the bound \(2\int k_t\,dt=2D-\mathcal G\).
\end{proof}

In particular \(\OPT\le2D\le2\). Let \(c^*(W)\) be the minimum cost
of connecting a set \(W\subseteq V\). A finite network using junctions
inside graph edges gives an upper bound on \(c^*(W)\) as well.
Subdivide at its junctions, remove cycles and nonrequired leaves,
then suppress degree-two subdivision vertices.

\subsection{Assignment levels and simultaneous flows}
Refine simultaneous mergers into binary mergers, totally ordered
consistently with time, and distinguish a left and a right child at
each merger. Use this refinement only for ordering and orientation.
It creates no intervals of activity or inactivity. Let \(e(p)\) be
the binary merger first joining the endpoints of \(p\). Define
\[
 a_r(t)=\max_{p:\,\tau_p>t} z_p^r,\qquad
 \Theta_r=\{\mu,2\mu,\ldots,\max_p z_p^r\}.
\]
A zero maximum gives the empty set of labels. Each label
\(\theta\in\Theta_r\) has mass \(\mu\), and integration in \(d\theta\)
means weighted summation at that root. Assign to \(\theta\) an
\emph{anchor} \(p\) with latest event \(e(p)\) among demands with
\(z_p^r\ge\theta\), breaking remaining ties by a fixed order.
Let \(J_\theta=\tau_p\) and denote by \(\alpha_{rp}\) the mass of
labels at \(r\) with anchor \(p\).

\begin{lemma}\label{lem:anchor}
For every \(I\subseteq\mathcal P\) we have
\begin{equation}\label{eq:envelope}
 \sum_{\tau_p>t}\alpha_{rp}=a_r(t),\qquad
 A=2\sum_{r,p}\alpha_{rp}\tau_p,\qquad
 \sum_{p\in I}\alpha_{rp}\le\max_{p\in I}z_p^r .
\end{equation}
Moreover \(A\le1\). For each root one may choose either endpoint of
each anchor label and send all its mass simultaneously to that root
under \(x^r\). This flow assertion still holds after dropping labels
or reassigning individual labels to any other demand with
\(z_p^r\ge\theta\).
\end{lemma}
\begin{proof}
An anchor is unsatisfied at \(t\) exactly when its level is at most
\(a_r(t)\). This proves the first two identities. Labels counted for
\(I\) are distinct and bounded by the maximum for \(I\), proving the
third assertion even after the stated changes. Until satisfied, an
anchor crosses exactly two active components. For each such component
\(U\) and root \(r\), the mass of anchors crossing \(U\) is at most
\(X_U^r\) by \eqref{eq:cut}. Consequently
\(A\le\int\sum_{U\in\mathcal A_t}X_U\,dt\le1\) by \eqref{eq:slack}.

For the flow assertion, join a supersource to the chosen endpoints
with capacities equal to their assigned masses. For \(U\) excluding
\(r\), the mass chosen inside \(U\) is at most the largest \(z_p^r\)
among demands meeting \(U\), hence at most
\(x^r(\delta^+(U))\). Max-flow min-cut gives a flow saturating all
supersource arcs, and scaling by \(1/\mu\) permits one path per label.
\end{proof}

\subsection{Reduction to stability and rounding}
Here are the two estimates we need, both under the normalization of
this section. Their proofs are independent of each other.

\begin{theorem}[Stability]\label{thm:stability}
If \(\OPT>2-10^{-80}\), then \(1-A<0.00012\).
\end{theorem}

\begin{theorem}[Rounding]\label{thm:rounding}
Every normalized feasible solution satisfies
\begin{equation}\label{eq:rounding}
 \OPT\le\frac{159}{80}+\frac{9395(1-A)+6114(1-D)}{240}.
\end{equation}
\end{theorem}

\begin{corollary}\label{cor:conditional}
Under the same normalization,
\[
 2-\OPT\ \ge\ \frac{(3-9395(1-A))_+}{3297}.
\]
In particular, \(A\ge0.9998\) implies \(\OPT\le1.99966\).
\end{corollary}
\begin{proof}
Write \(s=2-\OPT\). Lemma~\ref{lem:contraction} gives \(s\ge2E\ge0\),
and \eqref{eq:rounding} gives \(240s+6114E\ge3-9395(1-A)\).
Use \(E\le s/2\) and \(240+6114/2=3297\).
\end{proof}

\begin{proof}[Proof of Theorem~\ref{thm:main}]
Assume Theorems~\ref{thm:stability} and~\ref{thm:rounding}.
In the normalized case suppose for a contradiction that \(\OPT>2-10^{-80}\).
Then \(E<10^{-80}\), and Theorem~\ref{thm:stability} followed by
\eqref{eq:rounding} yields
\[
 2-\OPT>\frac{3-9395\cdot0.00012-6114\cdot10^{-80}}{240}
          >0.0078 ,
\]
a contradiction. Undoing the scaling proves the bound relative to
the cost of every rational feasible solution for positive rational
costs. An optimal such solution exists by rationality of the LP.
For positive real costs, approximate each cost within relative error
\(\nu\in(0,1)\) by a rational number. Both optima change by factors
in \([1-\nu,1+\nu]\) since the feasible sets do not change. Let
\(\nu\) decrease to zero.

Finally contract zero-cost edges, delete trivial demands and retain
all other indices. Project any LP solution by summing the root columns
and arc capacities with a common image, dropping loops. Every quotient
cut pulls back to an original cut, so this projection is feasible and
does not increase cost. An integer solution lifts by restoring free
edges. Components without remaining demands require no purchases.
In every other component a demand can assign positive mass only to
roots within that component, by the cut of the whole component.
Applying the connected positive-cost result separately and summing
proves the theorem in full generality.
\end{proof}

\section{Paths in the growth tree}\label{sec:paths}

We begin the proof of Theorem~\ref{thm:stability}. Throughout this proof
we assume that \(L=1\) and \(\OPT>2-10^{-80}\), and we fix
\[
  \epsilon=10^{-40},\qquad \kappa=10^{-5},\qquad
  \eta=10^{-7},\qquad \gamma=10^{-2}.
\]
We shall account for the length of the growth tree by two families of
paths. One family follows the paths of the anchor flow towards its root.
The other starts at terminals and runs upwards in the growth tree. We
first arrange that the terminals retained in the second family are
expensive to connect.

\subsection{Greedy identifications}

Start with no identifications. Whenever a set \(W\) of original vertices
has marginal gain
\(\Delta\mathcal G(W)>(1+\epsilon)c^*(W)\), buy a minimum-cost network
connecting \(W\) and identify the vertices of \(W\). Each step reduces
the number of classes of the initial partition, so the procedure
terminates. We allow sets of arbitrary size in this argument.

Let \(\Pi\) be the final gain. The marginal gains telescope, so the cost
of all purchases is at most \(\Pi/(1+\epsilon)\).
Lemma~\ref{lem:contraction} gives
\[
  \OPT\le 2D-\Pi+\frac{\Pi}{1+\epsilon},
  \qquad
  2E+\frac{\epsilon}{1+\epsilon}\Pi<\epsilon^2 .
\]
In particular, by \eqref{eq:slack},
\begin{equation}\label{eq:budgets}
  E\le\epsilon^2,\qquad Q\le2\epsilon^2,\qquad \Pi\le2\epsilon .
\end{equation}
We evaluate all subsequent marginal gains relative to this same final
partition. The stopping condition is
\begin{equation}\label{eq:stop}
  \Delta\mathcal G(W)\le(1+\epsilon)c^*(W)
  \qquad (W\subseteq V).
\end{equation}

At time \(t\) call two vertices equivalent if they belong to the same
class of the relation generated by the final identifications and all
growth components at \(t\), including inactive ones. These classes can
only coalesce as time increases. If \(b_t(W)\) counts the classes meeting
\(W\) that contain an active component, identifying \(W\) merges precisely
the classes it meets. Thus
\begin{equation}\label{core:marginal}
  \Delta\mathcal G(W)=2\int_0^\infty (b_t(W)-1)_+\,dt .
\end{equation}
Call an active component \emph{marked} if its class contains another
active component. Write \(\mathcal M_t\) for the marked components and
put \(Y_r(t)=\sum_{U\in\mathcal M_t}X_U^r\). Each class with \(b\ge2\)
active components contributes \(b\le2(b-1)\) marks. Integrating this
count and using \eqref{eq:slack} for the excess cut capacity gives
\begin{equation}\label{core:marked}
  \int_0^\infty\sum_r Y_r(t)\,dt
  =\int_0^\infty\left(|\mathcal M_t|+
        \sum_{U\in\mathcal M_t}(X_U-1)\right)dt
  \le\Pi+E .
\end{equation}

\subsection{Downward targets}

Fix a root \(r\). For each anchor demand choose the endpoint that joins
the component of \(r\) later, breaking ties arbitrarily and assigning time
\(\infty\) to an endpoint that never joins it. For each label \(\theta\)
the chosen endpoint is outside the root component at all times
\(s<J_\theta\), since otherwise both endpoints would already be inside.
Use Lemma~\ref{lem:anchor} to route all these labels simultaneously to
\(r\), and denote the path of label \(\theta\) by \(F_\theta\).

For every non-event time \(s<J_\theta\) at which the root component is
active, designate the port of the first arc of \(F_\theta\) entering that
component as a \emph{downward target} of label \(\theta\). We retain
both the physical point and its direction. Its image in \(T\) lies at
distance \(H_r(s)\) from \(\phi(r)\). On the active intervals,
\(dH_r(s)=ds\), so the total tree length of the targets, weighted by
label mass, and the total error of their paths satisfy
\begin{equation}\label{eq:descend}
  \mathcal H=\sum_r\int H_r(J_\theta)\,d\theta,\qquad
  \sum_r\int q_r(F_\theta)\,d\theta\le Q .
\end{equation}
Indeed, the flow uses each directed arc \(a\) with mass at most
\(x_a^r\). This is also a bound on the target mass at each directed
point of \(a\), since each label designates only one entry per~boundary.

If several connections are made to the same label, one suffix of
\(F_\theta\) suffices to carry them all to \(r\). Start at the earliest
connection in path order. For its port \(p\) the cost of the suffix is
\[
   d_r(p)+q_r(F_\theta[p,r])
      \le H_r(J_\theta)+q_r(F_\theta).
\]
This uses additivity and nonnegativity of \(q_r\) and holds regardless
of the order of the corresponding growth times.

\subsection{Vertical paths and their representatives}

We now partition the positive-length edges of \(T\) into vertical paths,
independently of \(r\). Pick an unused edge with no unused edge above
it. Its component separates a demand \(p_i=\{u_i,v_i\}\) with \(u_i\)
inside. Take the entire path from \(\phi(u_i)\) to the upper end of
this edge. If the edge ends at time \(h_i\), then
\(\tau_i:=\tau_{p_i}\ge h_i\). The component of \(u_i\) is active
throughout \([0,h_i)\), so the path has length \(h_i\). All edges on
it are available. Indeed, while an edge is unused, a path taking any
edge below it would have to continue through it by the choice of the
uppermost edge. Repeating the construction gives \(\sum_i h_i=D\).

For each root \(r\) let \(w_i\) be the first time \(u_i\) and \(r\)
belong to the same component, using the zero-length merger of all final
components after growth stops if necessary. We suppress \(r\) in
quantities attached to the pair \((r,i)\). Put
\[
  g_i^0=\min\{h_i,w_i\},\qquad z_i=z_{p_i}^r,\qquad
  S^0=\sum_{r,i}g_i^0z_i .
\]
Consider an active component \(U\) at a non-event time \(t\). Its tree
point belongs to exactly one vertical path \(i\). For \(r\notin U\)
we count \(z_i\) in the integrand of \(S^0\). For \(r\in U\) we
count \(a_r(t)\ge z_i\) in the integrand of \(\mathcal H\), by
\eqref{eq:envelope}. Both contributions are at most \(X_U^r\).
In the second case every unsatisfied demand has an endpoint outside
\(U\), and the cut on that side gives the bound. Summing over roots
therefore gives a value between \(1=\sum_r z_{p_i}^r\) and \(X_U\).
Integration yields \(D\le S^0+\mathcal H\le1\).

Let \(g_i\) be the supremum of the non-event times \(t\in(0,g_i^0)\)
at which the component of \(u_i\) is unmarked, with supremum zero for
the empty set. Retain only indices with \(g_i z_i>0\) and put
\(S=\sum_{r,i}g_i z_i\). On each discarded terminal interval the
component is marked and separates \(p_i\), up to event times. Since
the vertical paths partition the tree edges, \eqref{eq:cut} and
\eqref{core:marked} give
\begin{equation}\label{eq:vertical}
  S^0-S\le\Pi+E,\qquad 1-\Pi-2E\le S+\mathcal H\le1 .
\end{equation}

Call a retained pair \((r,i)\) a \emph{source} and \(u_i\) its
representative. For \(t<g_i\) the representative is alive and outside
the root component. For a fixed root, two representatives
\(u_i,u_j\) with \(g_i\le g_j\) are inequivalent
at every \(t<g_i\). To see this, choose a non-event time in \((t,g_i)\)
at which the component of \(u_i\) is unmarked. The two components are
active and distinct then, since otherwise the paths would share a
positive-length segment. The representatives are thus inequivalent
at the chosen time and hence also at \(t\). Consequently, for every
nonempty set \(I\) of indices of the same root,
\begin{equation}\label{eq:rep}
  \Delta\mathcal G(\{u_i:i\in I\})
  \ge 2\left(\sum_{i\in I}g_i-\max_{i\in I}g_i\right).
\end{equation}
Indeed, in \eqref{core:marginal} we may count just the representatives
with \(g_i>t\), subtracting one whenever this set is nonempty.

\section{A path replacement lemma}\label{sec:replacement}

Different representatives of the same root can use the same arc
capacity in their witness flows. Summing the error of these flows
directly could count that capacity once for each representative. We
use \eqref{eq:rep} to control the overlap of neighborhoods of the
representatives. This will allow us to replace the paths while
preserving their endpoints and controlling the sum of their costs.

\begin{lemma}\label{lem:replace}
For each \((r,i)\) take at most \(z_i/\mu\) simple directed path
copies \(P\) in the physical graph. A copy with endpoints \(v,w\)
must satisfy
\[
  d_r(v)-d_r(w)\le g_i,\qquad
  d_G(u_i,x)\le1.02g_i\quad(x\in P).
\]
For each copy give every directed arc a cost measure \(d\sigma_P\)
with piecewise constant density and \(dq_r\le d\sigma_P\le3\,dc\).
Suppose there is a nonnegative measure \(d\nu^r\) on the directed arcs,
common to all \(i\) of root \(r\), such that for each \(i\) separately
we have the measure inequality
\[
    \sum_{P\text{ traversing the segment}}\mu\,d\sigma_P
       \le d\nu^r ,
\]
where we consider each directed segment after subdivision at path
endpoints and sum only over copies of this source.
Write \(V_*=\sum_{r,a}\int_a d\nu^r\). For every
\(0<\lambda\le1/100\) there are simple directed paths \(C_P\) with the
same respective endpoints as \(P\) such that
\begin{equation}\label{eq:replace}
   \sum_{r,i,P}\mu\,\sigma_P(C_P)
      \le \frac{60V_*}{\lambda}+70\lambda .
\end{equation}
The replacement paths are free to use all arcs, including those of
zero capacity.
\end{lemma}

\begin{proof}
Fix a root \(r\). We first obtain two bounds for the closed balls
\[
    B_i=\{x:d_G(u_i,x)\le1.05g_i\},\qquad
    2^{m_i}\le g_i<2^{m_i+1},\quad m_i\in\mathbb Z .
\]
At any point at most three balls of the same scale \(m_i\) can meet.
Indeed, if four meet, write \(R\) for the sum of their four lengths
\(g_i\). The largest length is at most \(0.4R\), since each of the
others is at least half as large. Connecting the centers through the
common point costs at most \(1.05R\), whereas \eqref{eq:rep} gives
gain at least \(1.2R\), contradicting \eqref{eq:stop}.

Next, if a curve \(P\) meets a family of balls \(B_j\) with
\(g_j\le b\), then
\begin{equation}\label{core:curve}
   \sum_j g_j\le 2c(P)+3b .
\end{equation}
Connect each center to a point of intersection and join these points
in order along the curve. By \eqref{eq:stop} and \eqref{eq:rep},
\[
   2\left(\sum_jg_j-b\right)
      \le 1.01\left(c(P)+1.05\sum_jg_j\right),
\]
which implies \eqref{core:curve}. Both constructions allow junctions
in edge interiors.

\emph{Discounts at a point.}
For each \(i\), use only balls with \(m_j<m_i\). In this family
consider chains of nested balls, each contained in the preceding ball
and of strictly smaller scale. Let \(d_j^*\) be the largest number of
balls in such a chain ending at \(B_j\). Put
\[
   \ell_i(x)=\max\bigl(\{d_j^*:x\in B_j,\ m_j<m_i\}\cup\{0\}\bigr),
   \qquad W_i(x)=(1+\lambda)^{-\ell_i(x)} .
\]
We claim that for every physical point \(x\),
\begin{equation}\label{core:point}
   \sum_{i:\,d_G(u_i,x)\le1.02g_i} W_i(x)\le 30/\lambda .
\end{equation}
Among the indices in this sum, if \(m_k-m_j\ge8\), then
\(g_j\le g_k/128\). Every point of \(B_j\) lies within
\(1.02g_k+2.07g_j<1.05g_k\) of \(u_k\), so \(B_j\subseteq B_k\).
List the distinct scales in the sum in increasing order. For an
index at the \(l\)-th scale, take one ball at each of the preceding
scales in positions \(1,9,17,\ldots\). Read in reverse order they
form a chain of length \(\lceil(l-1)/8\rceil\), all containing \(x\).
By the multiplicity bound at each scale, the sum in \eqref{core:point}
is at most
\[
  3\left(1+8\sum_{k\ge1}(1+\lambda)^{-k}\right)
     =3(1+8/\lambda)\le30/\lambda .
\]

\emph{Removing the discount.}
Fix one copy \(P\) for \(i\) and abbreviate \(d\sigma_P\) to
\(d\sigma\). Let \(C=C_P\) be a shortest path from \(v\) to \(w\)
for the cost \(W_i\,d\sigma\). Each ball meets each edge in a finite
union of intervals, so a finite subdivision suffices. Costs are
nonnegative, and we can delete cycles to make \(C\) simple.

For a ball \(B_j\) of smaller scale meeting \(C\), compare the part
of \(C\) from its first to its last contact with \(B_j\) to two
physical shortest paths through \(u_j\). The latter stay in \(B_j\)
and have combined length at most \(2.1g_j\). Throughout the ball,
\(W_i\le(1+\lambda)^{-d_j^*}\). Shortest path optimality and
\(d\sigma\le3\,dc\) therefore give
\begin{equation}\label{core:local}
    \int_{C\cap B_j} W_i\,d\sigma
        \le 6.3g_j(1+\lambda)^{-d_j^*}.
\end{equation}
This bounds all visits to the ball together.

Take a chain attaining \(\ell_i(x)\). Its \(l\)-th ball has depth
exactly \(l\), since a longer chain ending there would extend to a
longer chain at \(x\). Every ball of this chain contains \(x\). Hence
\[
\begin{aligned}
   1-W_i(x)
     &=\lambda W_i(x)\sum_{l=1}^{\ell_i(x)}(1+\lambda)^{l-1}\\
     &\le\lambda W_i(x)
          \sum_{\substack{j:\,m_j<m_i\\ x\in B_j}}
                    (1+\lambda)^{d_j^*}.
\end{aligned}
\]
Integrate on \(C\) against \(d\sigma\). The factor for each ball
cancels the discount in \eqref{core:local}. By \eqref{core:curve}
with \(b=g_i\),
\[
\begin{aligned}
  \sigma(C)-\int_C W_i\,d\sigma
     &\le6.3\lambda\bigl(2c(C)+3g_i\bigr)\\
     &\le12.6\lambda\,\sigma(C)+31.5\lambda g_i .
\end{aligned}
\]
The second inequality follows from
\(c(C)=q_r(C)+d_r(v)-d_r(w)\le\sigma(C)+g_i\).
Since \(1-12.6\lambda\ge0.874\), optimality of \(C\) yields
\begin{equation}\label{core:onepath}
   \sigma(C)\le2\int_P W_i\,d\sigma+70\lambda g_i .
\end{equation}

\emph{Summing over copies.}
For each fixed \((r,i)\), the measure bound on the original paths
gives
\[
   \sum_P\mu\int_P W_i\,d\sigma_P
     \le\sum_a\int_{a\cap\{x:\,d_G(u_i,x)\le1.02g_i\}}
                           W_i\,d\nu^r .
\]
Summing first over \(i\) and applying \eqref{core:point}, then summing
over \(r\), bounds the total by \(30V_*/\lambda\). The second term of
\eqref{core:onepath} contributes at most \(70\lambda S\le70\lambda\)
by the bound on the number of copies and \eqref{eq:vertical}.
Together these prove \eqref{eq:replace}.
\end{proof}

\section{Early entries into the root component}\label{sec:early}

The component of \(r\) may be inactive for a long interval and later
resume growth. Thus a point close in tree distance to the top of a
vertical path may correspond to a much earlier time on the root side.
We restrict the downward targets so that such an early entry provides
an additional terminal that can be connected cheaply. We will then use
the stopping condition to bound the total weight of the indices
admitting early entries.

\subsection{Which entry ports to retain}

In each interval between growth events, choose for every active
component one demand it separates. Make this choice independently of
the root. Fix a non-event time \(s\) and a root \(r\) whose component
\(R=R_r(s)\) is active. Write \(H=H_r(s)\) and let the demand chosen
for \(R\) be \(\{b,c\}\), where \(b\in R\) and \(c\notin R\). Denote
its satisfaction time by \(\sigma\) and its assignment to \(r\) by
\(\zeta\). The component of \(r\) remains active from \(s\) until
\(\sigma\), when \(c\) first joins it. As \(c\) is alive until then,
\begin{equation}\label{core:old}
   s<\sigma,\qquad
   d_r(c)=\sigma+H_r(\sigma)=2\sigma-s+H .
\end{equation}
Fix for this root and interval a witness flow of mass \(\zeta\) from
\(c\) to \(r\), taking the empty family if \(\zeta=0\). We call this
the historical flow. We also use the potential
\[
   \psi_r(x)=d_G(x,r)-d_r(x)\ge0 .
\]
Along any directed path its negative variation is dominated by
\(dq_r\). Indeed, on any subpath from \(x\) to \(y\), the drop in
\(d_G(\cdot,r)\) is at most the length of the subpath. Subtracting
the drop in \(d_r\) gives the assertion by additivity of \(q_r\).

We test the incoming ports of \(R\) only when \(H>0\) and
\(\sigma\le H/\kappa\). At all other times every incoming port is
admissible. When the test applies, a port \(p\) is \emph{admissible}
if all four conditions~hold.
\begin{enumerate}
\item Some copy of the historical flow first enters \(R\) at \(p\)
  and has accumulated error at most \(\gamma H\) up to \(p\).
\item \(\psi_r(p)\le\gamma H\).
\item At some non-event time in \([\sigma-\gamma H,\sigma)\) the
  component of \(c\) is unmarked.
\item During \([0,s]\) the total time for which the component of \(r\)
  is active and marked is at most \(\gamma H\).
\end{enumerate}
At a port passing the test we have two physical connections. The
historical prefix from \(c\) to \(p\) costs at most
\(2\sigma-s+\gamma H\) by \eqref{core:old} and \(d_r(p)=H\).
A shortest path from \(p\) to \(r\) costs at most \((1+\gamma)H\).

These tests require only a finite subdivision. Within an interval of
fixed components, the first entering arc of each historical copy is
fixed and its port moves affinely with \(s\). The prefix error and
distances at this port are piecewise affine. The last two tests use
intersections with finitely many intervals of constant marking status.

\begin{lemma}\label{lem:historical}
For each active root component \(R_r(s)\), let \(B_r(s)\) be the sum
of \(x_a^r\) over arcs entering it at inadmissible ports. Set \(B_r(s)=0\)
when the component is inactive. Then
\[
    B_{\mathrm{hist}}:=\sum_r\int_0^\infty B_r(s)\,ds<10^{-36}.
\]
\end{lemma}

\begin{proof}
Fix \(r,s\) for which the test applies. Test each historical copy at
its first entry, using its own prefix in the first condition. The mass
of copies passing all four tests is bounded by the capacity of
admissible incoming arcs. Thus \(B_r(s)\) is at most \(X_R^r-\zeta\)
plus the mass of failing copies. The first term is nonnegative by
\eqref{eq:cut}. Since all roots in \(R\) use the same demand, these
terms sum to at most \(X_R-1\) for that component. Their total integral
is at most \(E\) by \eqref{eq:slack}.

We bound the four causes of failure separately. For fixed \(r\),
the active intervals of its component have disjoint interiors in the
coordinate \(H=H_r(s)\), and \(ds=dH\) there. At each \(s\) the
historical flow is dominated by \(x^r\). To control reuse by the
flows for different \(s\), we interchange the nonnegative integrals
and bound \(\int dH/H\) at a fixed arc point or a fixed~time~\(t\).

\emph{Prefix error.}
If a prefix has error greater than \(\gamma H\), integrate
\(dq_r/(\gamma H)\) along it up to the first point where the accumulated
error reaches \(\gamma H\). This counts the copy once. Each point \(x\)
used in this integral lies on the exterior side of the tree boundary
of \(R\), since the copy has yet to enter \(R\). By \eqref{core:old},
\[
    H\le d_r(x)\le d_r(c)+\gamma H\le 3H/\kappa .
\]
At a fixed directed point \(x\) we therefore have
\(\kappa d_r(x)/3\le H\le d_r(x)\). Summing over roots and arcs gives
at most \(\gamma^{-1}\ln(3/\kappa)Q\).

\emph{Potential at entry.}
If \(\psi_r(p)>\gamma H\), the suffix from \(p\) to \(r\) has negative
variation at least \(\gamma H/2\) while \(\psi_r\) is in
\([\gamma H/2,\gamma H]\), since the potential ends at zero.
Integrate \(2\,dq_r/(\gamma H)\) on this part. For fixed \(x\),
\(\psi_r(x)/\gamma\le H\le2\psi_r(x)/\gamma\), giving a total of
at most \(2\gamma^{-1}\ln(2)Q\).

\emph{Marking near satisfaction.}
If the third condition fails, the component of \(c\) is marked
almost everywhere on \([\sigma-\gamma H,\sigma)\) and separates
\(\{b,c\}\). Its cut capacity for \(r\) is at least \(\zeta\), so
\[
   \zeta\le\frac{1}{\gamma H}
                 \int_{\sigma-\gamma H}^{\sigma} Y_r(t)\,dt .
\]
Here \((1-\gamma)H\le t\le H/\kappa\), whence
\(\kappa t\le H\le2t\). By \eqref{core:marked} this contributes at
most \(\gamma^{-1}\ln(2/\kappa)(\Pi+E)\).

\emph{Earlier marking of the root component.}
If the last condition fails, at least \(\gamma H/2\) units of active
marked time remain in \([\gamma H/2,s]\). At those times the demand
is still unsatisfied, so at least one endpoint lies outside the root
component. The cut on the outside gives root capacity at least
\(\zeta\). Thus
\[
   \zeta\le\frac{2}{\gamma H}\int_{\gamma H/2}^s Y_r(t)\,dt .
\]
Now \(\kappa t\le H\le2t/\gamma\), giving at most
\(2\gamma^{-1}\ln(2/(\kappa\gamma))(\Pi+E)\).

Combining the bounds gives
\[
\begin{aligned}
   B_{\mathrm{hist}}
     &\le E+\frac{\ln(12/\kappa)}{\gamma}Q\\
     &\quad+\frac{\ln(2/\kappa)+2\ln(2/(\kappa\gamma))}{\gamma}
                      (\Pi+E)\\
     &\le E+1500Q+4700(\Pi+E)<10^{-36}.
\end{aligned}
\]
Here we used \(\ln(1.2\cdot10^6)<15\),
\(\ln(8\cdot10^{19})<47\), and \eqref{eq:budgets}.
\end{proof}

\subsection{The weight of early sources}

For source \(i\) of root \(r\), let \(b_i^*\) be the point at distance
\(g_i\) above \(\phi(u_i)\) on its vertical path, and let
\(D_i=d_T(b_i^*,\phi(r))\). Write \(e_i\) for the total active time
of the component of \(u_i\) in \([g_i,w_i]\). Following the tree path
from \(u_i\) to \(r\) gives
\[
    D_i=e_i+H_r(w_i),\qquad d_r(u_i)=g_i+D_i .
\]
Call the source \emph{early} if at some non-event time \(s=s_i\)
the root component is active and has an admissible incoming port
\(p\) such that, with \(H=H_r(s)\),
\begin{equation}\label{eq:earlytest}
\begin{gathered}
   s<(1-\kappa)g_i,\qquad H\ge\kappa g_i,\qquad D_i-H\le\eta g_i,\\
   d_G(u_i,p)\le(1+5\eta)g_i .
\end{gathered}
\end{equation}
Fix one such time and port for each early source.

\begin{lemma}\label{lem:early}
The total weighted length of early sources satisfies
\[
       \sum_{(r,i)\ \mathrm{early}}g_i z_i<10^{-23}.
\]
\end{lemma}

\begin{proof}
Fix an early source and abbreviate \(g_i\) to \(g\). Since \(w_i\ge g\),
\begin{equation}\label{core:short}
   e_i+H_r(g)-H\le D_i-H\le\eta g .
\end{equation}
The interval \((s,g)\) has length greater than \(\kappa g\), yet the
root component is active for at most \(\eta g\) in it. Choose a
non-event time \(s_0\in(s,g)\) when this component is inactive.
In the notation of \eqref{core:old}, we have
\[
    s<\sigma\le s_0<g\le H/\kappa .
\]
Indeed, before \(\sigma\) the root component would still separate
\(\{b,c\}\) after time \(s\). Thus the four tests applied at \(p\)
and all passed. We can connect \(u_i\) through \(p\) to \(r\) for
at most
\begin{equation}\label{core:toroot}
   (1+5\eta)g+1.01H .
\end{equation}

\emph{The additional gain from \(r\) and \(c\).}
Consider any second vertex \(u'\) alive throughout \([0,g)\). We will
use networks joining \(u_i\) and \(u'\) to \(r\), including the route
through \(p\) in \eqref{core:toroot}. Adding \(r,c\) to the set of
designated vertices \(\{u_i,u'\}\) increases the marginal gain by
at least
\[
   2(1-\gamma)H+2(\sigma-\gamma H).
\]
To verify this, observe that at \(s_0\) the vertices \(r,c\) belong
to one inactive component, whereas \(u_i,u'\) are both alive.
Consequently, up to \(s_0\) neither \(r\) nor \(c\) can have been in
the same growth component as either of the two live vertices.

By the fourth test, for at least \((1-\gamma)H\) units of time
in \([0,s]\) the root component is active and unmarked. It then
contributes a separate class in \eqref{core:marginal}. By the third
test the component of \(c\) is active and unmarked at some time in
\([\sigma-\gamma H,\sigma)\). At that time \(c\) is inequivalent
to both \(u_i\) and \(u'\), hence it is inequivalent to both throughout
\([0,\sigma-\gamma H)\), when it is also alive. Whenever both counts
apply, \(r\) and \(c\) still belong to different growth components,
and the root component is unmarked. Thus the two classes counted are
distinct. Since \(u_i,u'\) already account for at least one active
class at all these times, both additional classes increase the~gain.

The only extra connection needed is the historical prefix from \(c\)
to \(p\). After subtracting its cost, the additional gain is at least
\begin{multline}\label{core:extra}
  2(1-\gamma)H+2(\sigma-\gamma H)-(2\sigma-s+\gamma H)\\
  =2H+s-5\gamma H\ge2.95H ,
\end{multline}
where \(s\ge H\). In applying \eqref{eq:stop} below, we include the
prefix in the total network cost.

\emph{Separation of lengths.}
For each root group the early sources by the intervals
\[
   [(1+\eta)^j,(1+\eta)^{j+1}),\qquad j\in\mathbb Z ,
\]
containing their lengths. Suppose two sources of the same root lie
in the same group, with \(g=g_i\le g_{i'}\). Then
\(s_{i'}<(1-\kappa)(1+\eta)g<g\), so \eqref{core:short} gives
\(H_r(s_{i'})\le H_r(g)\le H+\eta g\). Join the two representatives
to \(r\) using \eqref{core:toroot} for each. The combined cost is
at most
\[
  (1+5\eta)(2+\eta)g+1.01(2H+\eta g)
     \le(2+13\eta)g+2.02H .
\]
Their gain is at least \(2g\) by \eqref{eq:rep}. Take \(u'=u_{i'}\)
in \eqref{core:extra} and add the historical prefix of \(i\).
For the full set \(\{u_i,u_{i'},r,c\}\), the gain exceeds the cost
by at least
\[
    0.93H-13\eta g>0.7\kappa g .
\]
The cost, including the prefix of length at most \(2\sigma-s+\gamma H\),
is less than \(7g\), since \(H\le s<\sigma<g\). This contradicts
\eqref{eq:stop} because \(7\epsilon<0.7\kappa\). Thus each group
contains at most one early source for each root.

\emph{Overlap of time intervals.}
Set \(N_0=2\cdot10^8\). A range of lengths with ratio at most eight
meets at most \(2+\ln(8)/\ln(1+\eta)\) groups. Since
\(\ln(1+\eta)\ge\eta/2\), even two such ranges meet fewer than
\(N_0\) groups in total.

We claim that for any root the intervals \([\tau_i/2,\tau_i)\)
of its early sources have multiplicity at most \(N_0\).
Fix \(t>0\) and consider the intervals containing it. The sources with
\(g_i\ge t/4\) have \(t/4\le g_i\le\tau_i\le2t\). Among the remaining
sources, if any, choose \(i\) with minimum \(g_i\). The component of
\(u_i\) is active up to \(t<\tau_i\), and \(e_i\le\eta g_i\)
by \eqref{core:short}. Hence
\(\min\{w_i,t\}-g_i\le\eta g_i\), which forces
\(w_i\le(1+\eta)g_i<t\). The root component is therefore active
throughout \([w_i,t]\).

For any other source \(j\) in this smaller range with \(g_j>w_i\),
the active time of the root component in \((s_j,g_j)\) is at least
\(\min\{g_j-w_i,\kappa g_j\}\) and at most \(\eta g_j\).
As \(\eta<\kappa\), we have \(g_j\le w_i/(1-\eta)\), which also
holds if \(g_j\le w_i\). Thus all lengths in the smaller range satisfy
\[
    g_i\le g_j\le\frac{1+\eta}{1-\eta}\,g_i .
\]
The two ranges give the claimed multiplicity bound. On each interval
\(z_i\le a_r(t)\). Integrating and using \eqref{eq:envelope} gives
\begin{equation}\label{core:time}
    \sum_{(r,i)\ \mathrm{early}}\tau_i z_i
       \le 2N_0\sum_r\int_0^\infty a_r(t)\,dt=N_0 A .
\end{equation}

\emph{Using the other endpoint.}
We now take \(v_i\), the other endpoint of \(p_i\), as the second
vertex. We first bound the weight of two exceptional families.

If \(\psi_r(v_i)>\eta g_i\), send a witness flow of mass \(z_i\)
from \(v_i\) to \(r\). On each path the negative variation of
\(\psi_r\) in the band \([\eta g_i/2,\eta g_i]\) is at least
\(\eta g_i/2\). At a fixed directed point \(x\), the lengths whose
bands contain \(\psi_r(x)\) have ratio at most two. Hence at most
\(N_0\) flows for this root charge \(x\), each dominated by \(x^r\).
Using \(dq_r\) to bound the variation, we obtain a total weight
\(\sum g_i z_i\) of at most \(2N_0Q/\eta\) for this family.

If \(u_i,v_i\) are equivalent at some time before \(\tau_i-\eta g_i\),
then throughout \([\tau_i-\eta g_i,\tau_i)\) their growth components
are distinct, active and equivalent. The component of \(u_i\) is
marked and separates \(p_i\). Therefore
\[
   g_i z_i\le\frac{1}{\eta}\int_{\tau_i-\eta g_i}^{\tau_i}Y_r(t)\,dt .
\]
The interval lies inside \([\tau_i/2,\tau_i)\). The multiplicity
bound and \eqref{core:marked} give total weight at most
\(N_0(\Pi+E)/\eta\) for this family.

For every remaining early source, identifying \(u_i,v_i\) has gain
at least \(2\tau_i-2\eta g\) by \eqref{core:marginal}. Their tree
path has length \(2\tau_i\) and shares at least its first \(g\) units
from \(u_i\) with the tree path to \(r\), since \(g\le\tau_i,w_i\).
Consequently
\[
    d_r(v_i)\le2\tau_i-g+D_i\le2\tau_i-g+H+\eta g .
\]
Connect \(v_i\) to \(r\) by a physical shortest path, using
\(\psi_r(v_i)\le\eta g\). Together with \eqref{core:toroot} this
costs at most \(2\tau_i+7\eta g+2.01H\). Since \(v_i\) is alive up to
\(\tau_i\ge g\), we can now use \eqref{core:extra} with \(u'=v_i\).
Including the historical prefix, the cost is less than \(7\tau_i\)
and the gain exceeds it by at least
\[
      0.94H-9\eta g>0.7\kappa g .
\]
By \eqref{eq:stop} we must have \(0.7\kappa g_i\le7\epsilon\tau_i\).
Multiply by \(z_i\), sum using \eqref{core:time}, and add the two
exceptional families. By \eqref{eq:budgets} and \(A\le1\),
\[
  \sum_{(r,i)\ \mathrm{early}}g_i z_i
   \le \frac{2N_0Q+N_0(\Pi+E)}{\eta}
            +\frac{10\epsilon N_0 A}{\kappa}<10^{-23}.\qedhere
\]
\end{proof}

\section{Matching path copies at physical points}\label{sec:glue}

We continue under the hypotheses of Theorem~\ref{thm:stability}, with
\(L=1\) and \(\OPT>2-10^{-80}\).
We will group path copies by anchor label and apply the greedy
stopping condition to the representatives in each group. To connect
them cheaply, we need the paths to meet at specified physical points.
We first mark points on the paths that can accept a connection.
We then choose a single position in the tree for each source \(i\).
This common choice will ensure that the group of any one label contains
at most one copy from \(i\).

\subsection{Replacing prefixes and marking targets}

For each root \(r\) and source \(i\), fix a witness flow of value \(z_i\)
from \(u_i\) to \(r\), decomposed into simple path copies of mass \(\mu\).
We suppress \(r\) in the notation for a source. On each copy let \(p\)
be the first physical point mapped to \(b_i^*\), the top of the vertical
path of length \(g_i\). Such a point exists since the continuous tree
image contains the tree path from \(\phi(u_i)\) to \(\phi(r)\). Follow the copy up to
\(p\), stopping earlier if the physical distance from \(u_i\) reaches
\(1.02g_i\). Count a tie as a stop at the distance~threshold.
Write \(P\) for the prefix traversed, keeping distinct copies separately
indexed even when their prefixes coincide.

The drop in \(d_r\) along \(P\) is at most \(g_i\). Indeed, before the
first visit to \(b_i^*\), the projection of the tree image onto
\([\phi(u_i),\phi(r)]_T\) cannot pass \(b_i^*\).
For this copy define a length measure on the whole directed graph by
\[
 d\sigma_P=dq_r+
 \mathbf{1}_{\{\text{directed segment outside }P\}}\,dc .
\]
The extra charge is waived only on segments traversed by \(P\) in the
same direction. Thus \(dq_r\le d\sigma_P\le 3\,dc\), and on the actual
prefix the measure is just \(dq_r\). For each fixed source the prefixes
respect \(x^r\), so we can use \(d\nu^r=x_a^r\,dq_r\) on arc \(a\) in
Lemma~\ref{lem:replace}. With \(V_*=Q\) and \(\lambda=\epsilon\),
\eqref{eq:replace} and \eqref{eq:budgets} give replacement paths \(C_P\)
with the same endpoints as \(P\) and
\begin{equation}\label{gl:first}
 V_1:=\sum_{r,i,P}\mu\,\sigma_P(C_P)
 \le \frac{60Q}{\epsilon}+70\epsilon\le 190\epsilon .
\end{equation}

Discard the copies with \(\sigma_P(C_P)>\eta g_i\).
Every copy stopped at the distance threshold is discarded, since then
\(q_r(C_P)\ge 1.02g_i-g_i>\eta g_i\).
Denote the set of retained copies of \(i\) by \(I_i\) and put
\(\widehat z_i=\mu|I_i|\). Each retained \(C_P\) goes from \(u_i\) to
the original point \(p\), with a drop in \(d_r\) of exactly \(g_i\).
Consequently
\begin{equation}\label{gl:prefix}
 c(C_P)=g_i+q_r(C_P)\le(1+\eta)g_i,\qquad
 \sum_{r,i}g_i(z_i-\widehat z_i)\le V_1/\eta .
\end{equation}

At each interior position of the vertical path of \(i\), take the first
upward crossing by \(C_P\). Mark this crossing as an \emph{upward target}
with label \(P\) if the original prefix \(P\) uses the same physical
point in the same direction. Otherwise the crossing incurs the extra
charge in \(d\sigma_P\). Since \(\phi\) is nonexpansive, the total tree
length left unmarked on this copy is at most \(\sigma_P(C_P)\).
Here and below we omit the finitely many boundary values of the
piecewise affine maps and the images of constant pieces when specifying
crossings. Physical paths retain their endpoints.

Combine the upward targets with the downward targets of
\eqref{eq:descend} at admissible ports. For a fixed root let
\(\mathcal T_a^r(x)\) be the set of target labels at physical coordinate
\(x\) of directed arc \(a\). Labels belong to the disjoint union of
\(\Theta_r\) and the \(I_j\). Define
\[
 h_a^r(x)=x_a^r-\mu|\mathcal T_a^r(x)|,\qquad
 B_*=\sum_{r,a}\int_a h_a^r\,dc .
\]

\begin{lemma}\label{gl:targets}
For each root, \(h_a^r(x)\ge 0\), and distinct directed ports at the
same tree position have disjoint sets of target labels. Moreover,
\begin{equation}\label{gl:unused}
 Q+B_*\le Q+\Pi+2E+(1+1/\eta)V_1+B_{\rm hist}
 <2\cdot10^{-31}.
\end{equation}
\end{lemma}

\begin{proof}
A tree position corresponds to an active component. If the component
excludes \(r\), only upward targets are possible, and at most one
vertical path contains the position in its interior. For that source,
every marked copy uses the directed segment on its original prefix,
so the marked mass is at most \(x_a^r\). If the component contains
\(r\), only downward targets are possible, and the joint flow of the
\(F_\theta\) gives the same bound. A segment with constant tree image
has no targets. In each direction of travel in the tree, a given label
marks only its first crossing of the prescribed boundary. This proves
the disjointness assertion.

All target lists are constant on a finite subdivision. We may split at
path endpoints, at changes of slope of the tree maps, and at the
boundaries of the admissibility tests. Splitting also at the preimages
on nonconstant pieces of the endpoints of all crossing ranges fixes
the order of the visits used for first crossings.

By \eqref{gl:first} and \eqref{gl:prefix}, the marked upward tree length,
weighted by mass, is at least \(S-V_1/\eta-V_1\). For the downward
targets, the mass lost at any active boundary is at most the
inadmissible incoming capacity there. Thus \eqref{eq:descend} and
Lemma~\ref{lem:historical} give a marked downward tree length of at
least \(\mathcal H-B_{\rm hist}\). The marked physical length, weighted
by mass, is \(1-B_*\) and is at least the sum of these two tree lengths.
Using \eqref{eq:vertical} gives the first inequality of \eqref{gl:unused}.
The second follows from \eqref{eq:budgets}, \eqref{gl:first},
\(B_{\rm hist}<10^{-36}\), \(\eta=10^{-7}\), and \(\epsilon=10^{-40}\).
\end{proof}

We fix these targets for the rest of the construction. A retained
prefix continues to supply targets even if its own copy later fails
to make a connection.

\subsection{Matching crossings on the original suffixes}

For each \(P\in I_i\) we seek a short connection from \(p\) to \(r\)
or to a target of the same root. The following choice depends only
on the source. If \(D_i<2\kappa g_i\), set \(d=8\kappa\) and seek a
direct connection to \(r\). Otherwise set \(d=4\eta\) and seek a port.
Put
\[
 a_i=dg_i/4,\qquad \mathcal J_i=[a_i/2,a_i].
\]
In the first case \(D_i<a_i\). In the second case \(a_i=\eta g_i<D_i\),
and all copies of \(i\) will use the same tree position, at a distance
\(y_i\in\mathcal J_i\) from \(b_i^*\) towards \(r\).

Let \(\pi(x)\) be the distance from \(b_i^*\) to the projection of
\(\phi(x)\) onto \([b_i^*,\phi(r)]_T\). This function is zero if
\(D_i=0\). Tree projection gives
\[
 \pi(p)=0,\qquad d_r(p)-d_r(x)\le\pi(x),\qquad |d\pi|\le dc .
\]
From \(p\) follow the \emph{original} suffix to the root in the direct
case, or to the first point with \(\pi=a_i\) in the port case.
If \(d_G(p,x)\) first reaches \(dg_i\) before or at the prescribed end,
stop there and declare a failure. Write \(P_1\) for the segment
traversed and \(w\) for its endpoint. In all cases
\begin{equation}\label{gl:local}
 \begin{aligned}
 d_r(p)-d_r(w)&\le a_i\le g_i,\\
 d_G(u_i,x)&\le (1+\eta+d)g_i<1.02g_i
                 \qquad (x\in P_1).
 \end{aligned}
\end{equation}
The second bound uses the replacement prefix to reach \(p\).
Every point visited on \(P_1\) can be joined to \(p\) by a physical
shortest path of cost at most \(dg_i\), regardless of the length
of \(P_1\). This gives the desired connection for direct copies that
reach \(r\) without stopping at the distance~threshold.

Consider a source seeking a port and the copies that reached
\(\pi=a_i\) without stopping at the threshold. On each directed
physical segment where \(\pi\) increases through values in
\(\mathcal J_i\), list the copies whose \(P_1\) traverses the segment
and the target labels available there. These lists can be fixed on a
finite subdivision by refining the one in Lemma~\ref{gl:targets} at
the endpoints of the \(P_1\), the changes of slope of \(\pi\), and
the boundaries of the range in question. Wherever \(\pi\) increases,
the tree image itself lies on \([b_i^*,\phi(r)]_T\), since projection is
constant on each branch off this path.

Match as many entries of the first list as possible to distinct entries
of the second. A match at a coordinate on the segment joins the crossing
and the target at exactly that physical point. The first list has mass
at most \(x_a^r\) by the original witness flow of \(i\). Hence the
unmatched mass at \(x\) on this segment is at most \(h_a^r(x)\).
Different sources make their matches independently.

For a copy in these lists, let \(L_P\) be the subset of \(\mathcal J_i\)
left after removing the \(\pi\)-images of all segments on which this
copy was matched. It is a finite union of intervals up to endpoints.
At a position in \(\mathcal J_i\setminus L_P\), one matched crossing suffices to make
a connection. At a position in \(L_P\), \emph{every} increasing
crossing by this copy is unmatched.

\subsection{Bounding failures and obtaining injections}

For a copy stopped at the distance threshold put \(L_P=\varnothing\).
For these copies and all copies in the port case, use the length measure
\[
 d\sigma'_P=dq_r+\mathbf{1}_{\{\pi\in L_P\}}(d\pi)_+
\]
on the whole directed graph, where \((d\pi)_+\) counts only increases
of \(\pi\). We have fixed \(L_P\) using \(P_1\) before defining this
measure on other paths. Its density is piecewise constant and lies
between \(dq_r\) and \(3\,dc\) in the sense of measures.
Successful direct copies require no \mbox{second replacement.}

For each fixed source, summing the first term along the actual
segments \(P_1\) with weights \(\mu\) gives at most \(x_a^r\,dq_r\)
on arc \(a\). The second term counts only unmatched crossings, even
if the same tree position is visited many times. Its sum is at most
\(h_a^r(x)\,dc\) on each directed segment since \((d\pi)_+\le dc\).
Thus the common measure for Lemma~\ref{lem:replace} is
\(d\nu^r=x_a^r\,dq_r+h_a^r(x)\,dc\). In view of \eqref{gl:local},
we may apply \eqref{eq:replace} with \(V_*=Q+B_*\) and
\(\lambda=10^{-15}\). The resulting paths \(C'_P\) from \(p\) to \(w\)
are used only for the estimate
\begin{equation}\label{gl:second}
 V_2:=\sum_{r,i,P}\mu\,\sigma'_P(C'_P)
 \le \frac{60(Q+B_*)}{10^{-15}}+70\cdot10^{-15}
 \le 8.3\cdot10^{-14},
\end{equation}
where the sum ranges over the copies just considered and we used
\eqref{gl:unused}.

Give each copy of source \(i\) weight \(\mu g_i\).
For a copy stopped at the distance threshold, any replacement path
satisfies
\[
 q_r(C'_P)\ge d_G(p,w)-a_i=3dg_i/4 .
\]
For a copy that reached \(\pi=a_i\) in the port case, the projection
of any replacement path goes from zero to \(a_i\), so its increasing
pieces cover \(L_P\). Thus \(\sigma'_P(C'_P)\ge |L_P|\), where
\(|L_P|\) denotes length. With a uniform choice of \(y_i\) in
\(\mathcal J_i\), such a copy fails with probability
\(8|L_P|/(dg_i)\). Including threshold stops, the expected contribution
of each copy to the failed weight is at most
\(8\mu\,\sigma'_P(C'_P)/d\).

Choose one \(y_i\) for each source seeking a port so that the failed
weight for that source is at most its average. The weight is constant
on each of finitely many open intervals, so we may avoid all subdivision
values, constant projection values, tree vertices, vertical path
endpoints, and positions corresponding to growth events. At \(y_i\)
choose one matched crossing for every successful copy, for example
the first matched one along \(P_1\). Use a shortest path from \(p\)
to the chosen port.

\begin{lemma}\label{gl:successor}
After declaring some additional copies to have failed, write
\(E_i^+\subseteq I_i\) for the successful copies and
\(B_i^-=I_i\setminus E_i^+\) for the failures. Then
\begin{equation}\label{gl:failed}
 \sum_{r,i}g_i\mu|B_i^-|<2\cdot10^{-6}.
\end{equation}
For each nonempty \(E_i^+\) there is a single injective successor map
of one of the forms
\[
 f_i:E_i^+\longrightarrow I_j\quad(g_j>g_i),
 \qquad
 f_i:E_i^+\longrightarrow\Theta_r
       \quad\bigl((1-\kappa)g_i\le J_{f_i(P)},\ \forall P\in E_i^+\bigr).
\]
In the first case the connection ends on \(C_{f_i(P)}\). In the second
it ends at \(r\) or at a downward target on \(F_{f_i(P)}\).
For each successful copy, the replacement prefix and the connection
together cost at most \((1+9\kappa)g_i\).
\end{lemma}

\begin{proof}
For direct connections, inject the successful copies arbitrarily into
the labels \(\theta\le z_i\) in \(\Theta_r\). There are \(z_i/\mu\) such
labels, each with \(J_\theta\ge\tau_i\ge g_i\).

For port connections, take the label of the chosen target. Two copies
of the same source cannot receive the same label. Indeed, both use the
same \(y_i\), and Lemma~\ref{gl:targets} forces two occurrences of that
label at this tree position to lie at the same directed port. There the
matching is one-to-one. The common position also determines which
successor space receives all the successful copies of \(i\).

If the component at the chosen position excludes \(r\), any match lies
on the unique vertical path \(j\) containing that position. The tree
path from \(u_i\) to \(r\) first goes up and then down. On its upward
part beyond \(b_i^*\), the growth time is at least \(g_i\). At the
chosen interior position on path \(j\) it is strictly below \(g_j\).
This gives \(g_j>g_i\).

If the component contains \(r\), let \(s\) be the corresponding growth
time. The downward port satisfies
\[
 D_i-H_r(s)=y_i\le\eta g_i,\qquad
 H_r(s)\ge(2\kappa-\eta)g_i\ge\kappa g_i .
\]
By \eqref{gl:prefix}, the route from \(u_i\) to this admissible port
costs at most \((1+\eta+4\eta)g_i\).
If \(s<(1-\kappa)g_i\) and any copy succeeded, this gives a witness
to \eqref{eq:earlytest}. Declare every such success of this source
a failure. By Lemma~\ref{lem:early}, the additional failed weight is
at most the sum of \(g_i z_i\) over early sources, which is less than
\(10^{-23}\). Each remaining downward connection to label \(\theta\)
satisfies \((1-\kappa)g_i\le s<J_\theta\).

Since \(d\ge4\eta\) in both cases, the averaging bound and
\eqref{gl:second} give
\[
 \sum_{r,i}g_i\mu|B_i^-|
 \le \frac{8V_2}{4\eta}+10^{-23}<2\cdot10^{-6}.
\]
Finally \((1+\eta+d)g_i\le(1+9\kappa)g_i\) for both choices of \(d\).
\end{proof}

\subsection{Composing the successor maps}

Fix \(r\) and form the disjoint union
\[
 \Omega_r=\Theta_r\sqcup\bigsqcup_i B_i^- .
\]
We retain the source tag on each failed copy. In decreasing order of
\(g_i\), define \(\Phi_i:I_i\to\Omega_r\) by
\[
 \Phi_i(P)=
 \begin{cases}
  (i,P),& P\in B_i^-,\\
  f_i(P),& P\in E_i^+,\ f_i(P)\in\Theta_r,\\
  \Phi_j(f_i(P)),& P\in E_i^+,\ f_i(P)\in I_j .
 \end{cases}
\]
Each \(\Phi_i\) is injective. Indeed, by Lemma~\ref{gl:successor}
the entire success set uses just one of the last two lines. The
restriction to that set is injective by induction, since \(g_j>g_i\)
in the last line. Its image consists of anchor labels and failures
of strictly longer sources, so it is disjoint from the image of \(B_i^-\).

For \(b\in\Omega_r\) let
\[
 \mathcal I_b=\{i:b\in\Phi_i(I_i)\},\qquad
 R_b=\sum_{i\in\mathcal I_b}g_i,\qquad
 M_b=\max_{i\in\mathcal I_b}g_i ,
\]
with \(M_b=0\) for the empty set. For each \(i\in\mathcal I_b\) there
is a unique \(P_i\) with \(\Phi_i(P_i)=b\). If \(f_i(P_i)\in I_j\),
then \(\Phi_j(f_i(P_i))=b\), so \(f_i(P_i)=P_j\). Thus the connection
ends on the very prefix \(C_{P_j}\) in this group. Several sources
may attach to that prefix at different points. We use their union as
an undirected network to connect representatives, with no further
flow requirements. Counting the copies once each gives
\begin{equation}\label{gl:count}
 \sum_r\sum_{b\in\Omega_r}\mu R_b
 =\sum_{r,i}g_i\widehat z_i .
\end{equation}

\begin{lemma}\label{gl:survive}
The total weight reaching anchor labels satisfies
\begin{equation}\label{gl:retained}
 S-L_*\le R_*:=\sum_r\int_{\Theta_r}R_\theta\,d\theta\le S,
 \qquad L_*=\frac{190\epsilon}{\eta}+6\cdot10^{-6}.
\end{equation}
\end{lemma}

\begin{proof}
Suppose \(b=(i,P)\) is a failure. Every successor chain in its group
ends at \(P\), so \(M_b=g_i\). The replacement prefixes and the
successful connections in the group join all its representatives at
cost at most \((1+9\kappa)R_b\). This includes \(C_P\) itself and
requires no connection out of \(P\). Applying \eqref{eq:rep} and
\eqref{eq:stop} to these representatives gives
\[
 2(R_b-g_i)\le (1+\epsilon)(1+9\kappa)R_b .
\]
Since \(2-(1+\epsilon)(1+9\kappa)>2/3\), we have \(R_b\le3g_i\).
By \eqref{gl:failed} the contribution of all failure groups to
\eqref{gl:count} is less than \(6\cdot10^{-6}\).
Now use \eqref{gl:prefix} and \eqref{gl:first} to bound the loss from
the initially discarded prefixes by \(190\epsilon/\eta\).
\end{proof}

\subsection{Connecting the representatives of an anchor label}

\begin{proof}[Proof of Theorem~\ref{thm:stability}]
Fix \(\theta\in\Theta_r\), and abbreviate
\(R=R_\theta\), \(M=M_\theta\), \(J=J_\theta\), and \(H=H_r(J)\).
The last source of each successor chain satisfies
\((1-\kappa)g_i\le J\), and earlier sources are shorter. Hence
\[
 M\le J/(1-\kappa)\le J+2\kappa J .
\]
Let \(W=\{r\}\cup\{u_i:i\in\mathcal I_\theta\}\).
All downward connections of the group land on the same path
\(F_\theta\). If there are any, take the first such point along the
path towards \(r\), and let \(s<J\) be its growth time. The suffix
from that point to \(r\) contains every other downward attachment and
costs at most \(H_r(s)+q_r(F_\theta)\le H+q_r(F_\theta)\), as in
\eqref{eq:descend}. Direct connections already reach \(r\). Coupled
with the internal connections of the group, this gives
\begin{equation}\label{gl:network}
 c^*(W)\le(1+9\kappa)R+H+q_r(F_\theta).
\end{equation}

Let \(Z_r(J)\) denote the total time in \([0,J)\) for which the
component containing \(r\) is active and marked. At \(0<t<M\), the
representatives with \(g_i>t\) occupy distinct active equivalence
classes, by the separation property used in \eqref{eq:rep}. None of
their components contains \(r\). Whenever \(t<J\) and the component
of \(r\) is active and unmarked, it contributes one further active
class. The number of these representatives integrates to \(R\),
and at least one is present throughout \((0,M)\). Thus
\eqref{core:marginal} gives
\begin{equation}\label{gl:gain}
 \begin{aligned}
 \Delta\mathcal G(W)
 &\ge 2\bigl(R-M+H_r(\min\{M,J\})-Z_r(J)\bigr)\\
 &\ge 2\bigl(R-J+H-2\kappa J-Z_r(J)\bigr).
 \end{aligned}
\end{equation}
For the last step use \(H-H_r(M)\le J-M\) if \(M\le J\), and
\(M-J\le2\kappa J\) otherwise. The bound also holds for the empty
group, when \(M=R=0\).

Combining \eqref{gl:network} and \eqref{gl:gain} with \eqref{eq:stop}
yields
\begin{equation}\label{gl:anchor}
 \begin{aligned}
 &\bigl(2-(1+\epsilon)(1+9\kappa)\bigr)R+(1-\epsilon)H\\
 &\hspace{2em}\le (2+4\kappa)J+(1+\epsilon)q_r(F_\theta)+2Z_r(J).
 \end{aligned}
\end{equation}
At time \(t\), the labels with \(J_\theta>t\) have mass \(a_r(t)\).
If the component \(U\) containing \(r\) is active, then
\(a_r(t)\le X_U^r\), since every unsatisfied demand has at least one
endpoint outside \(U\). Summing first over the labels and then over
time, we obtain from \eqref{core:marked}
\[
 \sum_r\int_{\Theta_r} Z_r(J_\theta)\,d\theta
 \le \int\sum_r Y_r(t)\,dt\le\Pi+E .
\]

Set \(\rho=(1+\epsilon)(1+9\kappa)-1\). Integrating
\eqref{gl:anchor} over the labels of all roots and using
\eqref{eq:envelope} and \eqref{eq:descend}, we conclude that
\[
 (1-\rho)R_*+(1-\epsilon)\mathcal H
 \le (1+2\kappa)A+(1+\epsilon)Q+2(\Pi+E).
\]
By \eqref{eq:vertical} and \eqref{gl:retained},
\(1-\Pi-2E\le S+\mathcal H\le R_*+L_*+\mathcal H\).
Using \(R_*,\mathcal H,A\le1\) and \eqref{eq:budgets} now gives
\[
 \begin{aligned}
 1-A
 &\le \Pi+2E+L_*+2\kappa+\rho+\epsilon
                  +(1+\epsilon)Q+2(\Pi+E)\\
 &\le 11\kappa+6\cdot10^{-6}+\frac{190\epsilon}{\eta}
        +(8+9\kappa)\epsilon+(6+2\epsilon)\epsilon^2\\
 &<0.00012 ,
 \end{aligned}
\]
where \(\kappa=10^{-5}\), \(\eta=10^{-7}\), and \(\epsilon=10^{-40}\).
\end{proof}

\section{Extracting representative demands}\label{sec:groups}

We return to an arbitrary rational feasible solution of cost \(L=1\).
Write \(\Delta=1-A\) and \(E=1-D\). To prove
Theorem~\ref{thm:rounding}, we start with the original growth process
and the anchor labels from Lemma~\ref{lem:anchor}. We will concentrate
the labels on a set of representative demands. We need to
control both the mass discarded in this step and the mass still needed
to bring each retained representative up to one unit.

\subsection{Grouping demands at a common fraction of their merger times}

For an active component \(U\), let
\[
 m_U^r=\sum_{p:\,|p\cap U|=1}\alpha_{rp},\qquad
 m_U=\sum_r m_U^r,\qquad
 p_U=X_U-m_U,\qquad l_U=X_U-1 .
\]
By \eqref{eq:cut} and Lemma~\ref{lem:anchor}, the labels of root \(r\)
whose anchors cross \(U\) have total mass \(m_U^r\le X_U^r\).
Thus \(p_U,l_U\ge0\). Each anchor crosses exactly two active components
until its endpoints merge, so \(\int\sum_{U\in\mathcal A_t}m_U\,dt=A\)
by \eqref{eq:envelope}. It follows from \eqref{eq:slack} that
\begin{equation}\label{gr:slack}
 \int\sum_{U\in\mathcal A_t}p_U\,dt\le\Delta,\qquad
 \int\sum_{U\in\mathcal A_t}l_U\,dt\le E .
\end{equation}

Fix \(\xi\in(0,1)\), excluding the finitely many values for which some
\(\xi\tau_p\) is an event time. For every \(p\in\mathcal P\), record the
unordered pair of components containing its endpoints at time \(\xi\tau_p\).
Group the demands by their binary merger event \(e(p)\) and their recorded
pair of components. Choose a representative \(p_g\) of each group \(g\) by a
fixed ordering of the demands. Write \(\tau_g=\tau_{p_g}\) and denote by
\(s_g,t_g\) the endpoints of \(p_g\) in the left and right children of
\(e(p_g)\), respectively.

The original mass of \(g\) is \(\beta_g=\sum_r\sum_{p\in g}\alpha_{rp}\).
For each root \(r\), transfer to \(p_g\) all labels \(\theta\in\Theta_r\)
whose anchor belongs to \(g\) and for which \(\theta\le z_{p_g}^r\).
Discard the remaining labels of \(g\). If \(m_{rg}\) is the mass transferred
at \(r\), then \(m_{rg}\le z_{p_g}^r\) and
\[
 \lambda_g:=\sum_r m_{rg}\le\min\{1,\beta_g\}.
\]
Retain the groups with \(\lambda_g\ge1/2\) and denote their family by
\(\mathcal R\). Define
\[
 A'=2\sum_{g\in\mathcal R}\tau_g\lambda_g,\qquad
 H'=2\sum_{g\in\mathcal R}\tau_g(1-\lambda_g).
\]
The transfers preserve merger times, so \(A'\le A\).

\begin{lemma}\label{gr:selection}
There is a common choice of \(\xi\) for which
\begin{equation}\label{gr:loss}
 A-A'+H'\le4\Delta+2E .
\end{equation}
\end{lemma}

\begin{proof}
Let \(U,W\) be the two components recorded for \(g\). We first show that
\begin{equation}\label{gr:missing}
 1-\lambda_g\le p_U+p_W .
\end{equation}
Fix \(r\) and consider the positive multiples of \(\mu\) up to \(X_U^r\),
each with mass \(\mu\). This set contains all labels at \(r\) whose anchors
cross \(U\), as well as all labels up to \(z_{p_g}^r\). Among the latter,
the mass whose anchors fail to cross \(U\) is therefore at most
\(X_U^r-m_U^r\). The same bound with \(W\) in place of \(U\) holds for the
other component. An anchor crossing both components has one endpoint in each.
All pairs between \(U\) and \(W\) have the same future binary merger event,
so this anchor has the same merger time as \(p_g\) and hence the same
sampling time. It belongs to \(g\). Consequently, every label up to
\(z_{p_g}^r\) whose anchor crosses both components is transferred to \(p_g\).
Summing the two bounds over \(r\) proves \eqref{gr:missing}.

For each group set
\[
 z_g=
 \begin{cases}
  \beta_g-\lambda_g+1-\lambda_g,& g\in\mathcal R,\\
  \beta_g,& g\notin\mathcal R.
 \end{cases}
\]
Then \(A-A'+H'=2\sum_g\tau_g z_g\), with the sum over all groups.
Put \(\bar p_U=\min\{p_U,1/2\}\) and
\(\bar\beta_g=\min\{\beta_g,1\}\). We claim that
\begin{equation}\label{gr:truncation}
 z_g\le(\beta_g-1)_++2\bar\beta_g(\bar p_U+\bar p_W).
\end{equation}
For a discarded group, \eqref{gr:missing} gives
\(\bar p_U+\bar p_W\ge1/2\). For a retained group it gives
\(\bar p_U+\bar p_W\ge1-\lambda_g\), since \(1-\lambda_g\le1/2\).
This proves the claim directly if the group is discarded or if it is
retained with \(\beta_g\ge1\). In the remaining case use
\[
 z_g-2\beta_g(1-\lambda_g)
   =(1-\beta_g)(1-2\lambda_g)\le0 .
\]

To average over \(\xi\), fix a time \(t\) and group all demands with
\(\tau_p>t\) by their events and their endpoint components at this time.
Apply the same rules for choosing a representative, transferring labels
and computing \(z_g\) to these groups, denoted by \(\mathcal B(t)\).
For each active component \(U\) the groups incident with \(U\) have total
original mass \(m_U\). Write \(u_U\) for the sum of \((\beta_g-1)_+\) over
these groups. Then
\[
 u_U\le(m_U-1)_+\le l_U,\qquad
 \sum_{g\text{ incident with }U}\bar\beta_g=m_U-u_U .
\]
Split the first term of \eqref{gr:truncation} equally between the two
components and assign each summand in the second term to its own component.
The charge to \(U\) is at most
\[
 \frac{u_U}{2}+2(m_U-u_U)\bar p_U
 \le\frac{u_U}{2}+2p_U+(l_U-u_U)
 \le 2p_U+l_U .
\]
Here \(m_U-u_U\le1+(l_U-u_U)\), \(l_U-u_U\ge0\), and \(2\bar p_U\le1\).

Now take \(\xi\) uniform on \((0,1)\). For a fixed binary merger event of
time \(\tau\), the groups formed at parameter \(\xi\) for this event are
exactly the groups of this event in \(\mathcal B(\xi\tau)\). Thus we
may substitute \(t=\xi\tau\) separately for each event and then sum.
By \eqref{gr:slack},
\[
 \begin{aligned}
 \mathbb E_\xi[A-A'+H']
 &=2\int\sum_{g\in\mathcal B(t)}z_g\,dt\\
 &\le2\int\sum_{U\in\mathcal A_t}(2p_U+l_U)\,dt
 \le4\Delta+2E .
 \end{aligned}
\]
Some common parameter outside the excluded finite set attains at most
this bound.
\end{proof}

\subsection{The difference of two flows to a common sink}

Fix such a parameter. From now on, sums over \(g\) range over \(\mathcal R\).
All transferred labels still satisfy their respective thresholds.
Lemma~\ref{lem:anchor} gives, for each \(r\), a flow \(f_s^r\) sending
\(m_{rg}\) units from each \(s_g\) to \(r\) simultaneously, and a flow
\(f_t^r\) doing the same from the vertices \(t_g\). Each flow separately
is bounded by \(x^r\). Take the flows to be rational and set
\[
 R^r=x^r-\max\{f_s^r,f_t^r\},\qquad
 O=\sum_r c(\min\{f_s^r,f_t^r\}),\qquad
 B_0=\sum_r c(R^r),
\]
where extrema and absolute values of arc vectors are taken coordinatewise
and \(c(f)=\sum_{a\in\mathcal D}c_af_a\).

\begin{lemma}\label{gr:difference}
The cost of the overlap of the two flows and of the unused capacity
satisfies
\begin{equation}\label{gr:overlap}
 O+B_0\le 1-A'+2E .
\end{equation}
\end{lemma}

\begin{proof}
Fix an active component \(U\). Among all original demands crossing \(U\), take
a demand \(p\) with latest event. Let \(m'_r\) be the total mass \(m_{rg}\)
of representatives crossing \(U\) at root \(r\), and let \(b_r\) be the
portion of this mass with event strictly earlier than \(e(p)\). Each
label counted by \(b_r\) originally chose an anchor with that same
earlier event. It satisfies \(\theta>z_p^r\), since otherwise \(p\) would
have been eligible. After transfer it satisfies
\(\theta\le z_{p_g}^r\le X_U^r\). The labels at \(r\) are distinct, so
\[
 \sum_r b_r\le\sum_r(X_U^r-z_p^r)=l_U .
\]

In the net outflow of \(f_s^r-f_t^r\) from \(U\), the two sink terms at \(r\)
cancel even if \(r\in U\). Thus a crossing representative contributes
\(m_{rg}\) or \(-m_{rg}\) according to which endpoint lies in \(U\), and
all other representatives contribute zero. The component \(U\) lies wholly
in one child of \(e(p)\), so representatives crossing \(U\) with that
event all contribute with the same sign. Hence
\[
 |f_s^r-f_t^r|(\delta U)\ge (m'_r-b_r)-b_r .
\]
Each representative \(p_g\) crosses two active components up to time \(\tau_g\).
Summing this inequality over roots and components and integrating in time,
we obtain
\[
 \sum_r c(|f_s^r-f_t^r|)\ge A'-2E
\]
by the edge payment bound and \eqref{gr:slack}. Finally,
\(R^r+\min\{f_s^r,f_t^r\}=x^r-|f_s^r-f_t^r|\), and
\(\sum_r c(x^r)=1\).
\end{proof}

\section{Rounding via rooted arborescences}\label{sec:round}

We will connect the endpoints of every retained representative and
complete the solution on the resulting quotient graph. A packing of
arborescences supplies several ways to make each connection. The choice
among them matters because a tree may also connect terminals in distinct
active components of the quotient, reducing the cost of completion.

All distances in the following definitions are in the original graph.
Put
\[
 \begin{aligned}
 D_g&=\dist_G(s_g,t_g), & A_{\rm dist}&=\sum_g D_g,\\
 H_0&=\sum_g(1-\lambda_g)D_g, & T_0&=1+O+B_0+H_0 .
 \end{aligned}
\]
Here \(H_0\) is the cost of supplying the missing mass by shortest paths.
We first derive a bound in terms of \(T_0\) and \(A_{\rm dist}\).

\begin{proposition}\label{rd:distance}
The retained representatives satisfy
\begin{equation}\label{rd:target}
 \OPT\le T_0+\frac{79}{80}(2T_0-A_{\rm dist})
             +\frac{29}{30}(2T_0-2A_{\rm dist}).
\end{equation}
\end{proposition}

\subsection{Packing trees with prescribed endpoint labels}

Building on the branching theorem of Bang-Jensen, Frank and Jackson~\cite{BFJ}, we use the preflow packing theorem as stated in
\cite[Theorem~18]{FS20} and \cite[Theorem~2.3]{FScompact}.
Let \(y\) be a nonnegative rational capacity vector on a digraph with
source \(\rho\). Suppose that at every other vertex the incoming
capacity is at least the outgoing capacity. Write \(\ell_v\) for the
minimum capacity of a cut from \(\rho\) to \(v\). For any positive rational
\(K\), there are out-arborescences \(T_j\) rooted at \(\rho\), possibly
nonspanning, with nonnegative weights \(\gamma_j\) such that
\[
 \sum_j\gamma_j=K,\qquad
 \sum_{j:\,a\in T_j}\gamma_j\le y_a,\qquad
 \sum_{j:\,v\in T_j}\gamma_j\ge\min\{K,\ell_v\}\quad(v\ne\rho).
\]
Parallel arcs may be merged before packing. To restore them, split the
weight of each tree using a merged arc in proportion to the original
capacities, repeating this operation for each merged arc in the tree.

For each root \(r\) let \(a_r^*=\max_p z_p^r\) and put
\(K_r=2\sum_g m_{rg}+a_r^*\). For \(K_r=0\) take the empty packing.
All sums of capacity costs still run over every root, because \(x^r\)
may be nonzero even when all its assignments vanish.
For an arc vector \(f\), write \(\overleftarrow f\) for its reversal.
On the original arcs set
\[
 y^r=\overleftarrow{f_s^r}+\overleftarrow{f_t^r}
           +R^r+\overleftarrow{R^r}.
\]
Since \(f_s^r+f_t^r+R^r=x^r+\min\{f_s^r,f_t^r\}\), we have
\(y^r\ge\overleftarrow{x^r}\). Add a sink \(b_r\) and, for each \(g\),
two arcs to \(b_r\) from \(s_g\) and \(t_g\), each of capacity \(m_{rg}\).
Label the arcs by the group and the respective endpoint. Add a dummy
arc from \(r\) to \(b_r\) of capacity \(a_r^*\), with its own label. Finally,
introduce a source \(\rho\) with a single arc to \(r\) of capacity \(K_r\).
All added arcs have cost zero.

\begin{lemma}\label{rd:packing}
For each \(r\) there is a packing of out-arborescences rooted at \(r\) on
the original graph, of mass \(K_r\) and arc usage bounded by \(y^r\).
Each tree carries exactly one label and contains the tail of its
labelled arc. The total mass carrying each label equals the capacity
of the corresponding arc. For every original demand \(p\), each of its
endpoints belongs to trees of mass at least \(z_p^r\).
\end{lemma}

\begin{proof}
The augmented capacity vector itself is a flow of value \(K_r\) from
\(\rho\) to \(b_r\). Indeed, \(R^r+\overleftarrow{R^r}\) is balanced, and
the excess inflow from the two reversed flows at any vertex other
than \(r\) is exactly the capacity of its arcs to \(b_r\). At \(r\), the
inflow from \(\rho\) also pays for the dummy arc and for any labelled
endpoint equal to \(r\). Thus the minimum cut to \(b_r\) has value \(K_r\).
For each original demand \(p\) and either endpoint \(v\), the minimum
cut from \(\rho\) to \(v\) has value at least \(z_p^r\). Indeed,
\(K_r\ge a_r^*\ge z_p^r\), and when \(v\ne r\) we may reverse a flow of
value \(z_p^r\) from \(v\) to \(r\) under \(x^r\).

For \(K_r>0\), apply the packing theorem at \(\rho\) with \(K=K_r\). Every tree of
positive weight contains \(b_r\) and uses exactly one arc entering it.
As these arcs have total capacity \(K_r\), every one is saturated by
the packing. Delete \(\rho\) and the leaf \(b_r\), keeping the label of
the arc that entered \(b_r\). The remaining tree is rooted at \(r\), and
deleting the two added vertices preserves the asserted coverage.
\end{proof}

Call each labelled tree an \emph{arm}. We distinguish copies even if
their trees coincide. An arm \(a\) of mass \(u_a\) comes with a walk of
length \(\ell_a\) in the underlying undirected graph. Start at \(r\) and
end at the tail of the labelled arc, traversing the unique path between
them once and making a round trip through every branch off this path.
Thus each edge off the path is traversed twice. For a dummy arm the
walk ends at \(r\).

\subsection{Choices of connections}

For each representative \(p_g\) form a group of options, of total
mass one, each of which connects \(s_g\) to \(t_g\). For fixed \(r,g\) with
\(m_{rg}>0\), pair every arm \(a\) labelled by \(s_g\) with every arm \(a'\)
labelled by \(t_g\) at this root and for this group. Give the option
consisting of these two arms mass \(u_a u_{a'}/m_{rg}\). By
Lemma~\ref{rd:packing} this preserves both marginals. The walk of
the option follows the first arm backwards to \(r\) and the second
forwards to \(t_g\). Combining these options over \(r\) gives mass
\(\lambda_g\). Give the remaining mass \(1-\lambda_g\) to a shortest
\(s_g\)--\(t_g\) path traversed once.

For each root, form a separate group in which each dummy arm is an
option of its own mass. Fill the remaining mass \(1-a_r^*\) with an
empty option. Shortest paths and empty options have no arms. Throughout
we use only options of positive mass. Each arm belongs to just one
group, and the masses of the options containing it sum to \(u_a\).

The purchase cost of an option is the sum of the costs of its trees,
counting repeated edges with multiplicity, or the length of its path
in the shortest path case. The empty option costs zero. Let \(T_c\) and
\(J_c\) be the sums over groups of the mean purchase cost and mean walk
length, respectively, using the option masses as probabilities. Then
\begin{equation}\label{rd:walk}
 \begin{aligned}
 T_c&\le\sum_r c(f_s^r+f_t^r+2R^r)+H_0=T_0,\\
 A_{\rm dist}&\le J_c\le2T_c-A_{\rm dist},\qquad
 Z:=J_c-A_{\rm dist}\ge0 .
 \end{aligned}
\end{equation}
Indeed, the tree costs are bounded by the packing capacities and
reversing arcs preserves cost. In each option for \(g\) the paths
traversed once join \(s_g\) to \(t_g\) and thus have total length at
least \(D_g\). The walk length is therefore at most twice the purchase
cost minus \(D_g\), and at least \(D_g\). A dummy walk has length exactly
twice the cost of its tree.

\subsection{Growth on the quotient and the cost of double visits}

Identify \(s_g\) with \(t_g\) for each \(g\), taking the transitive closure.
Every choice of one option per group connects the entire preimage of
each quotient vertex. Hence we can lift a completion on the quotient
to \(G\) once these options are purchased. Project all original demands
to the quotient and drop trivial pairs. Run the ordinary growth process
on this instance. Until we return to the original graph, \(\mathcal A_t\),
the first inactivity times \(d_v\), and the term \emph{alive} refer to
this new process. Write \(Y=\int|\mathcal A_t|\,dt\).

For a purchased network, let \(N_t\) count the active components in which
some live vertex is connected by this network to a live vertex of
another active component. Count each such component once. By
Lemma~\ref{lem:contraction}, the cost of completion is at most
\begin{equation}\label{rd:completion}
 2Y-\int N_t\,dt .
\end{equation}
Indeed, use the connections of the purchased network as initial
identifications. Any resulting equivalence class at time \(t\) containing
\(j\ge2\) active components saves \(2(j-1)\ge j\) per unit time. This accounts
for every component counted by \(N_t\).

Each option walk projects to a closed walk in the quotient. For an
active component \(U\), let \(w(U)\) be half the sum, over the groups, of the
mean number of crossings of its cut by these~walks.

\begin{lemma}\label{rd:deficit}
The quotient growth satisfies
\begin{equation}\label{rd:cuts}
 \begin{aligned}
 \int\sum_{U\in\mathcal A_t} w(U)\,dt&\le J_c/2,\\
 \int\sum_{U\in\mathcal A_t}(1-w(U))_+\,dt&\le Z/2,\\
 2Y&\le J_c+Z .
 \end{aligned}
\end{equation}
\end{lemma}

\begin{proof}
The first bound follows by summing the payment bound for each edge
traversal. The last follows from the first two by
\(1\le w(U)+(1-w(U))_+\).

To prove the middle bound, fix an active component \(U\) and choose one
original demand \(p\) separated by its cut, the same for all roots.
Pull the cut back to \(G\). For each root \(r\), let \(S\) be the side
excluding \(r\), and \(v_S\) the original endpoint of \(p\) in \(S\). In an
option with arms at \(r\), count the arms that visit \(v_S\), at most
once per arm. By Lemma~\ref{rd:packing} and the marginal identities,
the sum of the mean counts over the groups is at least
\(\sum_r z_p^r=1\).

Compare this count in each option with half the number of crossings
of its walk. A dummy arm visiting \(v_S\) must cross at least twice.
In a two-arm option the labelled endpoints lie on the same side of
the cut. If both lie outside \(S\), each visiting arm crosses at least
twice. If both lie in \(S\), each arm crosses at least once. Hence the
count can exceed half the number of crossings only when both arms
visit the same original vertex \(v_S\) and both labelled endpoints lie
in \(S\). The excess is then at most one. Options without arms give
no positive excess. Taking positive parts before averaging can only
increase the bound on \((1-w(U))_+\).

Fix a two-arm option for \(g\) at \(r\). The sets \(S\) obtained from all
growth cuts by choosing the side excluding \(r\) are laminar. Indeed,
two components in the quotient growth are nested or disjoint. Complementing both when
both contain \(r\) reverses containment, and complementing just one
interchanges containment and disjointness. Pullback preserves these
relations. All sets giving positive excess contain \(s_g,t_g\), so
they form a chain. If there are any, choose a smallest such set and
let \(v_*\) be its witness \(v_S\). Every cut giving positive excess
separates \(r\) from \(v_*\). A shortest path in \(G\) from \(r\) to \(v_*\)
projects to a walk crossing every such cut. The payment bound on this
walk shows that the total duration of these cuts, counted with
multiplicity, is at most \(\dist_G(r,v_*)\).

Both arm walks visit \(v_*\) in \(G\). Each prefix from \(r\) to a visit
costs at least \(\dist_G(r,v_*)\), and concatenating one reversed suffix
with the other suffix joins \(s_g\) to \(t_g\). If the option walk has
length \(\ell\), this gives
\[
 D_g\le\ell-2\dist_G(r,v_*).
\]
Thus the integrated positive excess of the option is at most
\((\ell-D_g)/2\), also valid when it has no positive excess. A shortest
path has \(\ell=D_g\), and for a dummy or empty option we may use
\(\ell/2\) as an upper bound. Summing with the option masses gives
\((J_c-A_{\rm dist})/2=Z/2\), as~required.
\end{proof}

\subsection{Pairing arms at a common root}

In this subsection a terminal is a quotient vertex that is an endpoint
of a remaining nontrivial demand. An arm visits a quotient vertex if
its walk visits any vertex in the preimage. Of the terminals visited
by an arm, choose one with latest first inactivity time \(d_v\) as its
\emph{representative terminal}, breaking ties arbitrarily. An arm
visiting no terminal will remain unpaired.

Two terminals belong to the same class if they have the same first
inactivity time and lie in the same component immediately after all
mergers at that time. All live terminals in a component are in one
class, since from then on they share the same component history.
The endpoints of any remaining demand are also in one class. Both
stay alive until they merge, and they have identical component
histories thereafter.

Fix a root \(r\) and a class. Arrange the arms at \(r\) whose representative
terminals belong to this class in depth-first order of their terminals
in the merger tree of the quotient, with ties broken arbitrarily.
Here we retain all leaves and all zero-length edges, joining final
components to an auxiliary root if necessary. In this order the
representative terminals in any growth component occur consecutively.
Place the arms around a circle in this order, giving arm \(a\) an interval
of length \(u_a\). If the circumference is \(M>0\), pair each position
\(s\in[0,M/2)\) with \(s+M/2\), giving the unordered pair mass \(ds\).
Subdividing at interval endpoints and their antipodes gives finitely
many pairs of arms. A pair may use the same arm twice, in which case
both occurrences count towards its marginal mass.

At any time the representative terminals on a circle are either all
alive or all past their first inactivity times. In the former case let
\(m(U)\) be their mass in a component \(U\) on this circle. The mass of
pairs with one representative terminal in \(U\) and the other outside
is exactly
\begin{equation}\label{rd:antipodes}
 \min\{m(U),M-m(U)\}.
\end{equation}
Indeed, the shorter of the two complementary intervals has length at
most \(M/2\) and is disjoint from its antipodal image up to endpoints.

For an active component \(U\) at time \(t\), define two quantities.
Let \(b(U)\) be the mass of pairs on all circles whose representative
terminals are alive and lie in \(U\) and another active component,
respectively. Let \(q(U)\) be the mass of individual arms that visit
a live terminal in \(U\) and a live terminal in another active component.
Count an arm at most once in \(q(U)\). Denote the contributions at root
\(r\) by \(b_r(U)\) and \(q_r(U)\).

\begin{lemma}\label{rd:pairing}
At every non-event time,
\begin{equation}\label{rd:paired}
 \sum_{U\in\mathcal A_t}(1-b(U)-q(U))_+
 \le\sum_{U\in\mathcal A_t}q(U),\qquad q(U)\le2w(U).
\end{equation}
\end{lemma}

\begin{proof}
For each \(U\) choose an original demand \(p\) whose projection crosses
\(U\), and let \(V_U\) be the component of the other endpoint. Both
projected endpoints are alive. Fix \(r\) and consider the circle for
their class at this root, using \(M=m(U)=m(V_U)=0\) for an empty circle.
An arm visiting the original endpoint in \(U\) has a live representative
terminal by the choice of its first inactivity time. If the representative
terminal is in \(U\), the arm contributes to \(m(U)\), since every live
terminal there belongs to this class. Otherwise the arm contributes
to \(q_r(U)\), even if its representative terminal belongs to another
class. Applying Lemma~\ref{rd:packing} at both endpoints yields
\[
 z_p^r\le m(U)+q_r(U),\qquad
 z_p^r\le m(V_U)+q_r(V_U).
\]
All live representative terminals in \(U\) at root \(r\) lie on the
specified circle. By \eqref{rd:antipodes},
\[
 z_p^r-b_r(U)\le
 \begin{cases}
 q_r(U),&m(U)\le M/2,\\
 q_r(V_U),&m(U)>M/2.
 \end{cases}
\]
In the second case \(b_r(U)=M-m(U)\ge m(V_U)\). Subtract \(q_r(U)\),
sum over roots and take the positive part. Only the terms \(q_r(V_U)\)
from the second case need be charged. For a fixed root and class there
is at most one component containing strictly more than half the mass
of the circle. Moreover, \(V_U\) determines the class through its live
terminals. Thus, for fixed \(r\), summing over \(U\) charges each
\(q_r(V_U)\) at most once, proving the first bound. For the second, an
arm counted in \(q(U)\) crosses the cut at least once. Its full mass
is counted among the option walks by the marginal identities.
\end{proof}

Measure sets of pairs \((t,U)\) with \(U\in\mathcal A_t\) by integrating
counting measure on the components over time. Define
\[
 F=\int\sum_{U\in\mathcal A_t}\min\{3,b(U)+2q(U)\}\,dt .
\]
For nonnegative \(b,q\) we have
\(\min\{3,b+2q\}\ge\min\{1,b+q\}+\min\{2,q\}\). Applying
\eqref{rd:paired} and then \eqref{rd:cuts} gives
\begin{equation}\label{rd:coverage}
 \begin{aligned}
 F&\ge Y-\int\sum_{U\in\mathcal A_t}(q(U)-2)_+\,dt\\
  &\ge Y-2\int\sum_{U\in\mathcal A_t}(w(U)-1)_+\,dt\\
  &\ge3Y-J_c-Z .
 \end{aligned}
\end{equation}
The last step uses \((w-1)_+=w-1+(1-w)_+\).

\subsection{Purchases that guarantee connections}

In each group take a cheapest option in its support as the baseline.
The sum \(P_0\) of these costs satisfies \(A_{\rm dist}\le P_0\le T_c\).
For arm \(a\), let \(e_a\) be the extra cost over its group's baseline
of a cheapest option containing \(a\). Since every option contains at
most two arms and its extra cost bounds \(e_a\) for each arm it contains,
the marginal identities give
\begin{equation}\label{rd:arm-cost}
 \sum_a u_a e_a\le2(T_c-P_0),\qquad \sum_a u_a\ell_a\le J_c .
\end{equation}

A candidate \(i\) uses one or two groups and specifies one option in
each, possibly with additional edges. It has a mass \(\mu_i\), an extra
cost \(h_i\ge0\) over the baselines of those groups, and a set \(C_i\)
of pairs \((t,U)\) for which its purchase guarantees that \(U\) is counted
by \(N_t\). The guarantee assumes that one option is eventually bought
in every other group, so that all identifications in the quotient are
realized. Costs continue to count edges with multiplicity.

For each arm \(a\), make a candidate of mass \(2u_a\) that buys a cheapest
option containing it, at extra cost \(e_a\). Its set \(C_i\) consists of
the pairs \((t,U)\) to which the arm contributes in \(q(U)\). All visited
vertices are connected by the purchased tree.

For each antipodal pair of arms \(a,a'\), make a candidate of the
pair's mass. Its set \(C_i\) consists of the pairs \((t,U)\) to which it
contributes in \(b(U)\). When the arms belong to different groups, buy
a cheapest option containing each specified arm in its own group.
This joins their representative terminals through the common root
at extra cost \(e_a+e_{a'}\).

When the arms belong to the same group, first buy a cheapest option
containing \(a\). On the walk of \(a'\) choose an occurrence of a preimage
of its representative terminal and buy the shorter of the prefix and
suffix at that occurrence. This costs at most \(\ell_{a'}/2\) and
reaches either the common root or a labelled endpoint of the group.
The purchased option connects the root and both labelled endpoints
in a representative group. In a dummy group both ends of the walk
are the root. Thus the prescribed connection is realized in either
case. Take the cheaper of this construction and the one interchanging
the arms. Its extra cost satisfies
\begin{equation}\label{rd:same-group}
 h_i\le\min\{e_a+\ell_{a'}/2,e_{a'}+\ell_a/2\}
 \le\frac{e_a+e_{a'}}2+\frac{\ell_a+\ell_{a'}}4 .
\end{equation}

\begin{lemma}\label{rd:candidates}
The candidates covering \((t,U)\) have total mass \(b(U)+2q(U)\).
The candidates using any one group have total mass at most six, and
\begin{equation}\label{rd:price}
 \sum_i\mu_i h_i\le6(T_c-P_0)+J_c/4 .
\end{equation}
\end{lemma}

\begin{proof}
The coverage identity follows from the prescribed sets. In each
group the arms have total mass at most two, since the option masses
sum to one. Each arm contributes twice its mass to individual candidates
and at most its mass to pair candidates, counting endpoints with
multiplicity. This proves the bound of six, including pairs within
the same group. For costs, each pair can be charged at most \(e_a\)
per incident arm \(a\), plus \(\ell_a/4\) per incident arm for pairs
within a group by \eqref{rd:same-group}. Hence
\[
 \sum_i\mu_i h_i\le
 3\sum_a u_a e_a+\frac14\sum_a u_a\ell_a .
\]
Apply \eqref{rd:arm-cost}.
\end{proof}

\subsection{Selecting candidates with disjoint groups}

Let \(C\) be the union of the sets covered so far, initially empty.
Among the remaining candidates choose one maximizing
\[
 |C_i\setminus C|-\tfrac54 h_i ,
\]
where \(|\cdot|\) denotes the measure on pairs \((t,U)\). Stop if there
is no candidate of positive score. Otherwise add \(C_i\) to the union
and remove the chosen candidate and all candidates sharing a group
with it. Denote the final union by \(C_*\), its measure by \(W\), and
the total extra cost of the chosen candidates by \(I\).

\begin{lemma}\label{rd:greedy}
The selection satisfies
\begin{equation}\label{rd:gain}
 F\le15(W-I)+\tfrac54\sum_i\mu_i h_i .
\end{equation}
\end{lemma}

\begin{proof}
The portion of \(F\) over \(C_*\) is at most \(3W\). On the complement
we can drop the truncation at three and use Lemma~\ref{rd:candidates}
to bound the contribution by \(\sum_i\mu_i|C_i\setminus C_*|\).
At a step with winning score \(\sigma\), every candidate \(i\) removed
in that step satisfies
\[
 |C_i\setminus C_*|\le |C_i\setminus C|\le\sigma+\tfrac54h_i ,
\]
where \(C\) is the union just before the step. The same bound with
\(\sigma=0\) holds for candidates remaining at termination. Each step
removes mass at most twelve, since the winning candidate uses at most
two groups. The sum of the winning scores telescopes to \(W-5I/4\).
It follows that
\[
 F\le3W+12(W-5I/4)+\tfrac54\sum_i\mu_i h_i ,
\]
which is \eqref{rd:gain}.
\end{proof}

\begin{proof}[Proof of Proposition~\ref{rd:distance}]
Execute the selected candidates and take the baseline in all unused
groups. The groups of the selected candidates are disjoint, so these
purchases cost at most \(P_0+I\) and guarantee \(\int N_t\,dt\ge W\).
Using \eqref{rd:completion}, \eqref{rd:gain}, \eqref{rd:price} and
\eqref{rd:coverage}, we obtain
\[
 \begin{aligned}
 \OPT
 &\le P_0+2Y-(W-I)\\
 &\le P_0+2Y-\frac{F}{15}+\frac1{12}\sum_i\mu_i h_i\\
 &\le \frac{P_0+T_c}{2}+2Y-\frac{3Y-J_c-Z}{15}+\frac{J_c}{48}\\
 &\le T_c+\frac{79}{80}J_c+\frac{29}{30}Z .
 \end{aligned}
\]
The last line uses \(P_0\le T_c\) and \(2Y\le J_c+Z\) from
\eqref{rd:cuts}. By \eqref{rd:walk}, \(T_c\le T_0\),
\(J_c\le2T_0-A_{\rm dist}\) and \(Z\le2T_0-2A_{\rm dist}\).
Substitution gives \eqref{rd:target}.
\end{proof}

\subsection{Returning to the original growth process}

\begin{proof}[Proof of Theorem~\ref{thm:rounding}]
Write \eqref{rd:target} as \(\OPT\le kT_0-lA_{\rm dist}\), where
\[
 k=\frac{589}{120},\qquad l=\frac{701}{240},\qquad
 k-l=\frac{159}{80},\qquad k/2-l=-\frac7{15}.
\]
In the original growth process, before time \(\tau_g\) any path joining
\(s_g\) to \(t_g\) crosses the cuts of both active endpoint components.
The edge payment bound gives \(D_g\ge2\tau_g\). To use this lower bound
in an upper estimate, combine the distance terms first. The coefficient
of \(D_g\) in \(kH_0-lA_{\rm dist}\) is \(k(1-\lambda_g)-l\), at most
\(k/2-l<0\) by the retention rule. Consequently
\[
 \begin{aligned}
 kH_0-lA_{\rm dist}
 &\le\sum_g 2\tau_g\bigl[k(1-\lambda_g)-l\bigr]\\
 &=(k-l)H'-lA' .
 \end{aligned}
\]
Using \(T_0=1+O+B_0+H_0\), the overlap estimate \eqref{gr:overlap},
and then \eqref{gr:loss}, we obtain
\[
 \begin{aligned}
 \OPT
 &\le k(2-A'+2E)+(k-l)H'-lA'\\
 &\le k-l+(k+l)\Delta+2kE+(k+l)(A-A'+H')\\
 &\le k-l+5(k+l)\Delta+(4k+2l)E\\
 &=\frac{159}{80}+\frac{9395(1-A)+6114(1-D)}{240}.
 \end{aligned}
\]
Here the second inequality uses \(1-A'=\Delta+(A-A')\) and \(H'\ge0\).
\end{proof}

\section{Concluding remarks}\label{sec:end}

The proof separates two quantitative questions. The first is how close
the assignment integral \(A\) must be to one when the minimum forest
cost is nearly twice the fractional cost. The second is how much the rounding
improves for a given \(A\). For example, Corollary~\ref{cor:conditional}
gives a positive saving whenever \(1-A<3/9395\). The much smaller
uniform saving in Theorem~\ref{thm:main} comes from the hypothesis
needed for the stability argument. Improving the dependence of the
path replacement and matching estimates on \(2-\OPT\) may allow a
stronger bound.

A separate question is whether one can achieve a uniform factor below
two relative to \(\BCR\) in polynomial time. In particular, the
stopping condition \eqref{eq:stop} tests arbitrary vertex sets against
their minimum connection costs, and the number of copies in the
matching argument depends on a common denominator of the fractional
solution. The proof does not give polynomial bounds for these steps.

\clearpage
\pdfbookmark[1]{Index of notation}{notation}
\section*{Index of notation}
\begingroup
\small
\noindent The last column points to a related equation or result. During the quotient growth in Section~\ref{sec:round}, \(\mathcal A_t\) and \(d_v\) refer to the quotient.\par
\medskip
\renewcommand{\arraystretch}{1.48}
\setlength{\tabcolsep}{3pt}
\noindent\begin{tabular*}{\linewidth}{@{\extracolsep{\fill}}>{\raggedright\arraybackslash}p{31mm}>{\raggedright\arraybackslash}p{106mm}r@{}}
\toprule
\multicolumn{3}{@{}l}{\bfseries The linear program and growth}\\
\midrule
\(B,\ L,\ \OPT\) & LP optimum, cost of the given solution, optimum forest cost & \eqref{eq:lp}\\
\(x_a^r,\ z_p^r\) & Arc capacity and demand assignment for root \(r\) & \eqref{eq:lp}\\
\(X_U^r,\ X_U\) & Cut capacity in both directions, per root and in total & \eqref{eq:cut}\\
\(\tau_p,\ d_v,\ H_v(t)\) & Merger time, first inactivity time, cumulative active time & \eqref{eq:slack}\\
\(D,\ E\) & Total active time in the original growth and slack \(1-D\) & \eqref{eq:slack}\\
\(d_r,\ q_r,\ Q\) & Tree distance to \(r\), path error, capacity-weighted error & \eqref{eq:slack}\\
\(\mathcal G,\ \Delta\mathcal G(W)\) & Gain from identifications and marginal gain for \(W\) & \ref{lem:contraction}\\
\(\Theta_r,\ J_\theta,\ \alpha_{rp}\) & Labels, anchor merger time, mass anchored at \(p\) & \eqref{eq:envelope}\\
\(a_r(t),\ A\) & Largest pending assignment per root and twice the total integral & \eqref{eq:envelope}\\
\midrule
\multicolumn{3}{@{}l}{\bfseries Stability}\\
\midrule
\(\Pi,\ Y_r(t)\) & Final greedy gain and capacity on marked cuts for \(r\) & \eqref{core:marked}\\
\(F_\theta,\ \mathcal H\) & Anchor path and weighted tree length of downward targets & \eqref{eq:descend}\\
\(u_i,\ g_i,\ z_i,\ S\) & Representative, trimmed length, assignment, total weight & \eqref{eq:vertical}\\
\(B_i,\ W_i\) & Ball about a representative and pointwise discount & \eqref{core:point}\\
\(\psi_r,\ B_{\rm hist}\) & Distance excess and total loss at inadmissible ports & \ref{lem:historical}\\
\(b_i^*,\ D_i\) & Top of the trimmed path and its tree distance to the root & \eqref{eq:earlytest}\\
\(V_1,\ V_2,\ B_*\) & Two replacement costs and the cost of capacity without targets & \eqref{gl:second}\\
\(I_i,\ E_i^+,\ B_i^-\) & Retained copies and their successful and failed subsets & \ref{gl:successor}\\
\(f_i,\ \Phi_i,\ R_*\) & Successor map, final map, weight reaching anchor labels & \eqref{gl:retained}\\
\midrule
\multicolumn{3}{@{}l}{\bfseries Rounding}\\
\midrule
\(m_{rg},\ \lambda_g\) & Transferred mass at \(r\) and its sum over the roots & \ref{gr:selection}\\
\(A',\ H'\) & Mass and deficit of retained groups, weighted by \(2\tau_g\) & \eqref{gr:loss}\\
\(O,\ B_0\) & Overlap cost of the two flows and cost of unused capacity & \eqref{gr:overlap}\\
\(D_g,\ A_{\rm dist},\ H_0\) & Endpoint distance, sum of distances, cost to fill deficits & \ref{rd:distance}\\
\(T_c,\ J_c,\ Z\) & Total mean purchase cost, total mean walk length, \(J_c-A_{\rm dist}\) & \eqref{rd:walk}\\
\(Y,\ N_t\) & Total active time and number of credited quotient components & \eqref{rd:completion}\\
\(w(U),\ b(U),\ q(U)\) & Half the expected crossing count, pair mass, single-arm mass & \eqref{rd:paired}\\
\(F,\ P_0,\ W,\ I\) & Capped coverage integral, baseline cost, coverage and extra cost & \eqref{rd:gain}\\
\bottomrule
\end{tabular*}
\endgroup
\clearpage

\pdfbookmark[1]{Use of generative AI}{ai-use}
\section*{Use of generative AI}
We completed this paper in collaboration with ChatGPT 6.3 Astra.
Each author takes full responsibility for its contents.

\begingroup
\pdfbookmark[1]{\refname}{references}
\small
\setlength{\emergencystretch}{3em}

\endgroup

\begin{thebibliography}{99}
\setlength{\itemsep}{.38em}

\bibitem{AKR}
A.~Agrawal, P.~N. Klein and R.~Ravi.
When trees collide: An approximation algorithm for the generalized
Steiner problem on networks.
\emph{SIAM J. Comput.} \textbf{24} (1995), no.~3, 440--456.
\href{https://doi.org/10.1137/S0097539792236237}{doi:10.1137/S0097539792236237}.

\bibitem{AGHJM}
A.~Ahmadi, I.~Gholami, M.~Hajiaghayi, P.~Jabbarzade and M.~Mahdavi.
Breaking a long-standing barrier: \(2-\varepsilon\) approximation for Steiner forest.
In \emph{66th IEEE Annual Symposium on Foundations of Computer Science
(FOCS 2025)}, IEEE, 2025, 373--444.
\href{https://doi.org/10.1109/FOCS63196.2025.00023}{doi:10.1109/FOCS63196.2025.00023}.

\bibitem{Alimi}
M.~Alimi.
An \(8/5\) rounding for half-integral Forest-BCR via root supports and circuit rank.
Preprint, 2026. \href{https://arxiv.org/abs/2608.21739}{arXiv:2608.21739}.

\bibitem{BFJ}
J.~Bang-Jensen, A.~Frank and B.~Jackson.
Preserving and increasing local edge-connectivity in mixed graphs.
\emph{SIAM J. Discrete Math.} \textbf{8} (1995), no.~2, 155--178.
\href{https://doi.org/10.1137/S0036142993226983}{doi:10.1137/S0036142993226983}.

\bibitem{BGTtree}
J.~Byrka, F.~Grandoni and V.~Traub.
The bidirected cut relaxation for Steiner tree has integrality gap smaller than 2.
Preprint, 2024. \href{https://arxiv.org/abs/2407.19905}{arXiv:2407.19905}.

\bibitem{BGT}
J.~Byrka, F.~Grandoni and V.~Traub.
On the bidirected cut relaxation for Steiner forest.
\emph{Math. Program.} (2026), published online 12 August 2026.
\href{https://doi.org/10.1007/s10107-026-02407-4}{doi:10.1007/s10107-026-02407-4}.

\bibitem{FS20}
Z.~Friggstad and C.~Swamy.
A constant-factor approximation for directed latency in quasi-polynomial time.
In \emph{28th Annual European Symposium on Algorithms (ESA 2020)},
LIPIcs \textbf{173} (2020), 52:1--52:20.
\href{https://doi.org/10.4230/LIPIcs.ESA.2020.52}{doi:10.4230/LIPIcs.ESA.2020.52}.

\bibitem{FScompact}
Z.~Friggstad and C.~Swamy.
Compact, provably-good LPs for orienteering and regret-bounded vehicle routing.
Preprint, 2017. \href{https://arxiv.org/abs/1708.01335}{arXiv:1708.01335}.

\bibitem{GW}
M.~X. Goemans and D.~P. Williamson.
A general approximation technique for constrained forest problems.
\emph{SIAM J. Comput.} \textbf{24} (1995), no.~2, 296--317.
\href{https://doi.org/10.1137/S0097539793242618}{doi:10.1137/S0097539793242618}.

\bibitem{GT}
A.~Gupta and V.~Traub.
Steiner forest: A simplified better-than-2 approximation.
Preprint, 2025. \href{https://arxiv.org/abs/2511.18460}{arXiv:2511.18460}.

\bibitem{PT}
P.~Paschmanns and V.~Traub.
The bidirected cut relaxation for Steiner tree: Better integrality gap bounds
and the limits of moat growing.
Preprint, 2026. \href{https://arxiv.org/abs/2602.19879}{arXiv:2602.19879}.

\end{thebibliography}
\end{document}